\documentclass[11pt]{article}
\usepackage[margin=1in]{geometry}
\usepackage{amsmath,amssymb,graphicx,booktabs,tabularx}
\usepackage[round,authoryear]{natbib}
\usepackage[hidelinks]{hyperref}
\newcommand{\vY}{\mbox{\boldmath $Y$}}
\newcommand{\vX}{\mbox{\boldmath $X$}}
\newcommand{\vB}{\mbox{\boldmath $B$}}
\newcommand{\vG}{\mbox{\boldmath $G$}}
\newcommand{\vI}{\mbox{\boldmath $I$}}
\newcommand{\vy}{\mbox{\boldmath $y$}}
\newcommand{\vM}{\mbox{\boldmath $M$}}
\newcommand{\vV}{\mbox{\boldmath $V$}}
\newcommand{\vW}{\mbox{\boldmath $W$}}
\newcommand{\vA}{\mbox{\boldmath $A$}}
\newcommand{\vxi}{\mbox{\boldmath $\xi$}}
\newcommand{\vbeta}{\mbox{\boldmath $\beta$}}
\newcommand{\veta}{\mbox{\boldmath $\eta$}}
\newcommand{\vmu}{\mbox{\boldmath $\mu$}}
\newcommand{\vDelta}{\mbox{\boldmath $\Delta$}}
\newcommand{\vomega}{\mbox{\boldmath $\omega$}}
\newcommand{\vGamma}{\mbox{\boldmath $\Gamma$}}
\newcommand{\vzero}{\mbox{\boldmath $0$}}
\title{MARV: MultivAriate exponential family-based SKAT and Burden tests for Rare Variant association analysis}
\author{Tianmei Niu$^{1}$, Ke Yu$^{2}$, \href{https://orcid.org/0000-0001-6433-2387}{Shan Luo}$^{1,*}$, and Shiyang Ma$^{3,1,*}$}
\date{}
\begin{document}
\maketitle
\begin{center}\small
$^1$School of Mathematical Sciences, Shanghai Jiao Tong University,\\
800 Dongchuan Road, Shanghai 200240, China\\[3pt]
$^2$School of Mathematics and Statistics, Nanjing University of Science and Technology,\\
200 Xiaolingwei Road, Nanjing 210094, China\\[3pt]
$^3$Institute of Clinical Medicine, Shanghai Jiao Tong University School of Medicine,\\
227 South Chongqing Road, Shanghai 200025, China\\[6pt]
$^*$Corresponding authors: Shan Luo (\href{mailto:sluomath@sjtu.edu.cn}{sluomath@sjtu.edu.cn}) and\\
Shiyang Ma (\href{mailto:mashiyang1991@sjtu.edu.cn}{mashiyang1991@sjtu.edu.cn})\\
Tianmei Niu (\href{mailto:niu_tm@sjtu.edu.cn}{niu\_tm@sjtu.edu.cn}), Ke Yu (\href{mailto:yukestat95@njust.edu.cn}{yukestat95@njust.edu.cn})
\end{center}
\begin{abstract}
Rare variant association studies (RVAS) are key to uncover the missing heritability of complex traits. Joint analysis of multiple correlated traits can boost power, especially when single-trait genetic effects are weak. Existing multi-trait methods, such as Multi-SKAT, extend the SKAT and Burden tests to multivariate outcomes but remain confined to the multivariate linear regression assuming Gaussian traits. In practice, outcomes often include binary, count, and continuous measures, where Gaussian assumptions may inflate Type I error or reduce power. To address this limitation, we propose \texttt{MARV}, a unified framework for multi-trait rare variant association testing under the multivariate exponential family distribution. \texttt{MARV} generalizes both SKAT and Burden tests to diverse outcome types while jointly modeling cross-trait correlations. We derive the test statistics and their asymptotic null distributions. Simulations demonstrate that \texttt{MARV} maintains valid Type I error control and achieves higher power than competitors, particularly for binary or count outcomes. The practical utility of \texttt{MARV} is further illustrated using the UK Biobank data.
\end{abstract}

\section{Introduction}

Genome-wide association studies (GWAS) have successfully identified numerous common variant associations, yet the contribution of rare variants remains underexplored \citep{lee2014rare}. Joint multi-trait analysis offers substantial advantages over single-trait approaches: by leveraging correlations among phenotypes, it can increase statistical power, particularly when the effect on a single trait is weak. For instance, the Multi-SKAT framework unifies multiple multi-trait rare variant tests through phenotype kernels and demonstrates improved power over single-trait SKAT in both simulations and real data \citep{dutta2019multi}.

Despite these advances, most existing multi-trait methods, including multi-trait Burden tests, Multi-SKAT, their combinations (e.g., SKAT-O), and recent deep learning-based approaches such as DeepRVAT \citep{clarke2024integration} and MultiSTAAR \citep{li2025statistical}, are built upon multivariate linear regression models. These methods can be unified as weighted sums of squares of single-variant score statistics and essentially test for shifts in the mean vector of multiple traits. While they incorporate inter-trait correlations via
phenotype kernels, their test statistics (e.g., Burden-MT, SKAT-MT, ACAT-V-MT) are quadratic forms in score statistics that evaluate whether the mean effect coefficient vector is zero. A fundamental limitation of this paradigm is its exclusive reliance on the multivariate Gaussian assumption. In practice, biomedical studies often collect outcomes of mixed types, including binary (e.g., disease status), count (e.g., number of comorbidities), and continuous measurements, for which the Gaussian assumption may be inappropriate,
leading to inflated type I error or reduced power.

The exponential family offers a more flexible and unified framework for modeling multivariate responses of diverse types, accommodating both continuous and discrete outcomes. However, existing theoretical results for variance component testing in generalized linear mixed models, such as the score tests proposed by \citet{lin1997variance}, are designed for random effects in clustered or longitudinal data, not for multi-trait rare variant association settings. The growing availability of biobank-scale data, together with scalable methods for multi-trait analysis, has rendered joint modeling of multiple phenotypes increasingly practicable. Nevertheless, existing approaches are largely confined to quantitative traits under Gaussian working models or depend on summary statistics for phenotype-network construction~\citep{li2025statistical, subedi2025network}. Consequently, they are not applicable to, nor can they be directly extended to, rare-variant analysis involving multivariate discrete outcomes, such as binary or count data.

In this paper, we propose \underline{M}ultiv\underline{A}riate exponential family-based SKAT and Burden tests for \underline{R} are \underline{V}ariant association (\texttt{MARV}), which extends the SKAT and Burden tests to multivariate responses from the exponential family. Our framework accommodates both continuous and discrete outcomes within a unified likelihood-based framework. We construct a score-type test for the null hypothesis that the genetic effect vector on all traits is zero, where inter-trait correlations are modeled via a working correlation matrix or a random effects structure. We evaluate the validity and power of MARV through extensive simulations and apply it to analyze real datasets from the UK Biobank.

\section{Multi-dimensional Generalized Linear Models}
\label{multiexponential}
In this section, we explore the use of generalized linear models equipped with canonical link functions \citep{chou1988identity} for RVAS with multi-dimensional response data. Specifically, given covariate vector $\vX_i\in \mathbb{R}^m$ and a genotype vector $\vG_{i}\in\mathbb{R}^s$, we assume that the multi-dimensional response vector $\vY_i\in\mathbb{R}^q$ follows an exponential family distribution \citep{efron1978geometry}, that is, its probability density function can be expressed as
	\begin{equation}
    \label{multiresexponential}
		f\left(\vy_i \mid \veta_i\right) = h\left(\vy_i\right) \exp \left\{\frac{\vy_i^{\top} \veta_i-\psi\left(\veta_i\right)}{\phi}\right\}.
	\end{equation}
Examples include the multivariate normal distribution, multivariate Poisson distribution \citep{inouye2017review}, multivariate Bernoulli distribution \citep{Bin2013Multivariate}, and Multivariate Dirichlet distribution \citep{letac2001expectation}, etc.
Denote
\[
\operatorname{E}(\vY_i|\vX_i, \vG_{i})=\vmu_i,\;\;
\operatorname{Var}(\vY_i|\vX_i, \vG_{i})=\vV(\vmu_i) = \phi v(\vmu_i).
\]
Assume that there exists a known function $g$ such that
\begin{equation}
\label{multireseta}
g(\vmu_i)=\veta_i=\vGamma \vX_i + \vB\vG_{i},
\end{equation}
where $\vGamma\in \mathbb{R}^{q\times m}$
and $\vB\in\mathbb{R}^{q\times s}$ are the coefficient matrices associated with the covariate vector and the genotype vector, respectively. The test of interest is
\begin{equation}
\label{multirestest}
H_0:\vB=\vzero\;\;\text{v.s}\;\;H_1:\vB\neq \vzero.
\end{equation}

\subsection{\texttt{MARV-SKAT}}

In this subsection, we introduce the \texttt{MARV-SKAT} for test \eqref{multirestest} under model assumptions \eqref{multiresexponential} and \eqref{multireseta}. Following the SKAT framework, we assume
\[
   \operatorname{E}(\vB)=\vzero,\;\;\operatorname{Var}(\operatorname{vec}(\vB))=\tau \Sigma_{G} \otimes \Sigma_{P}.
\]
Here $\otimes$ denotes the Kronecker product. $\Sigma_G$
is a variant-level kernel that models the relationship among the effects of variants within the same genetic set, whereas $\Sigma_P$ is a phenotype-level kernel that models the relationship among the effects of a variant across multiple phenotypes. \eqref{multirestest} is equivalent to
		\begin{equation}
			\label{multiresSKATtest}
			H_{0}:\tau=0\;\;\text{v.s}\;\;H_{1}:\tau\neq 0.
		\end{equation}
To introduce the test statistic, we first introduce some notations. Let $\mathcal{Y} = (\vY_1^{\top}, \ldots, \vY_n^{\top})^{\top} \in \mathbb{R}^{nq}$ denote the response vector stacked by subjects and
\begin{eqnarray*}
    \vmu_{i} &=& (\mu_{i1}, \cdots, \mu_{iq})^{\top}, \quad \vmu = (\vmu_1^{\top}, \cdots, \vmu_n^{\top})^{\top} \in \mathbb{R}^{nq},\\
    \veta_i &=& (\eta_{i1}, \cdots, \eta_{iq})^{\top}, \quad \veta = (\veta_1^{\top}, \cdots, \veta_n^{\top})^{\top} \in \mathbb{R}^{nq},\\
    \vG_i&=&(G_{i1},\ldots,G_{is})^{\top}, \quad \vG^{\top} = (\vG_{1}, \cdots, \vG_{n})\in\mathbb{R}^{s\times n}.
\end{eqnarray*}
Define the integrated quasi-loglikelihood as follows:
	$$\ell_i(\vGamma,\vB)\propto \int _{\vY_i}^{\vmu_i} (\vY_i-\vmu)^{\top} \vV_{i}^{-1} (\vY_i-\vmu)d\vmu
	$$
 where $\vV_i=\vA_i^{1 / 2} \mathbf{R} \vA_i^{1 / 2}$ and $\vA_i=\operatorname{diag}\left\{\sigma_{i 1}^2, \ldots, \sigma_{i q}^2\right\}$,
 $\sigma_{ij}^2$ is the variance of $Y_{ij}$ for $j=1,2,\ldots,q$, and
 $\mathbf{R}$ is the working correlation matrix. Inspired by the work of \citet{lin1997variance}, a simple two-term Taylor expansion is employed, which yields

 \begin{equation}
\begin{aligned}
&\exp\left\{\sum_{i=1}^n\ell_i(\vGamma,\vB)\right\}                                      \\[2pt]
&\approx
\exp\left\{\sum_{i=1}^n\ell_i(\vGamma,\vzero)\right\}
\biggl(
1+
\sum_{i=1}^n
\frac{\partial \ell_i(\vGamma,\vzero)}{\partial \veta_i^{\top}}
\frac{\partial \veta_i}
{\partial \operatorname{vec}(\vB)^{\top}}
\operatorname{vec}(\vB)                                      \\[2pt]
&\quad
+\frac{1}{2}\operatorname{vec}(\vB)^{\top}
\biggl[
\biggl\{
\sum_{i=1}^n
\left(
\frac{\partial \veta_i}
{\partial \operatorname{vec}(\vB)^{\top}}
\right)^{\top}
\frac{\partial \ell_i(\vGamma,\vzero)}
{\partial \veta_i}
\biggr\}                                                        \\[2pt]
&\qquad\qquad \times
\biggl\{
\sum_{i=1}^n
\frac{\partial \ell_i(\vGamma,\vzero)}
{\partial \veta_i^{\top}}
\frac{\partial \veta_i}
{\partial \operatorname{vec}(\vB)^{\top}}
\biggr\}                                                        \\[2pt]
&\qquad
+
\sum_{i=1}^n
\left(
\frac{\partial \veta_i}
{\partial \operatorname{vec}(\vB)^{\top}}
\right)^{\top}
\frac{\partial^2 \ell_i(\vGamma,\vzero)}
{\partial \veta_i\partial \veta_i^{\top}}
\frac{\partial \veta_i}
{\partial \operatorname{vec}(\vB)^{\top}}
\biggr]
\operatorname{vec}(\vB)
\biggr).
\end{aligned}
\label{exp-qlikili}
\end{equation}
where we ignore higher-order terms. Moreover, using the identity
$\operatorname{vec}(\vB\vG_i)=(\vG_i^{\top}\otimes \mathbf{I}_q)
\operatorname{vec}(\vB)$, we have:
\begin{eqnarray}
        \frac{\partial \veta_i}{\partial \operatorname{vec}(\vB)^{\top}} &=& \vG_{i}^{\top} \otimes \mathbf{I}_{q}, \nonumber \\
	\frac{\partial \ell_i(\vGamma,\vzero)}{\partial \veta_i}&=&\vDelta_i \vV_i^{-1}(\vY_i-\vmu_i),\nonumber\\
        \operatorname{E}[\operatorname{vec}(\vB)\operatorname{vec}(\vB)^{\top}]
        &=& \tau \Sigma_{G}\otimes \Sigma_{P}, \label{derivativesMARVSKAT}
\end{eqnarray}
where $\vDelta_i = \operatorname{diag}\{1/g^{\prime}(\mu_{i1}),\ldots,1/g^{\prime}(\mu_{iq})\}$.
Denote \begin{equation}
	    L(\vGamma,\tau)\propto \int \exp\left\{\sum_{i=1}^n\ell_i(\vGamma,\vB)\right\}
	dF(\vB,\tau)\label{int-qlikili}
	\end{equation}
where $F(\vB,\tau)$ is the cumulative distribution function of $\vB$. Plugging \eqref{exp-qlikili} into \eqref{int-qlikili}, the linear term
vanishes because
$\operatorname{E}\{\operatorname{vec}(\vB)\}=\vzero$, we obtain
\begin{equation*}
\begin{aligned}
L(\vGamma,\tau)
&\propto
\exp\left\{\sum_{i=1}^n \ell_i(\vGamma,\vzero)\right\}        \\[2pt]
&\quad \times
\biggl\{
1+\frac{1}{2}
\operatorname{Tr}\biggl(
\biggl[
\biggl\{
\sum_{i=1}^n
\left(
\frac{\partial\veta_i}
{\partial\operatorname{vec}(\vB)^\top}
\right)^\top
\frac{\partial\ell_i(\vGamma,\vzero)}
{\partial\veta_i}
\biggr\}                                                        \\[2pt]
&\qquad\qquad \times
\biggl\{
\sum_{i=1}^n
\frac{\partial\ell_i(\vGamma,\vzero)}
{\partial\veta_i^\top}
\frac{\partial\veta_i}
{\partial\operatorname{vec}(\vB)^\top}
\biggr\}                                                        \\[2pt]
&\qquad\quad
+
\sum_{i=1}^n
\left(
\frac{\partial\veta_i}
{\partial\operatorname{vec}(\vB)^\top}
\right)^\top
\frac{\partial^2\ell_i(\vGamma,\vzero)}
{\partial\veta_i\partial\veta_i^\top}
\frac{\partial\veta_i}
{\partial\operatorname{vec}(\vB)^\top}
\biggr]                                                        \\[2pt]
&\qquad\qquad \times
\operatorname{E}_{\vB}\biggl\{
\operatorname{vec}(\vB)
\operatorname{vec}(\vB)^\top
\biggr\}
\biggr)
\biggr\}.
\end{aligned}
\label{qlikili2}
\end{equation*}
Consequently, differentiating the log integrated likelihood with respect to
$\tau$ at $\tau=0$ gives a variance-component score proportional to
\begin{equation}
\begin{aligned}
&\left.
\frac{\partial \log L(\vGamma,\tau)}
{\partial \tau}
\right|_{\tau=0}                                                    \\[2pt]
&\quad \propto
\frac{1}{2}
\operatorname{Tr}
\biggl(
\biggl[
\biggl\{
\sum_{i=1}^n
\left(
\frac{\partial \veta_i}
{\partial \operatorname{vec}(\vB)^\top}
\right)^\top
\frac{\partial \ell_i(\vGamma,\vzero)}
{\partial \veta_i}
\biggr\}                                                            \\[2pt]
&\qquad\quad \times
\biggl\{
\sum_{i=1}^n
\frac{\partial \ell_i(\vGamma,\vzero)}
{\partial \veta_i^\top}
\frac{\partial \veta_i}
{\partial \operatorname{vec}(\vB)^\top}
\biggr\}                                                            \\[2pt]
&\qquad
+
\sum_{i=1}^n
\left(
\frac{\partial \veta_i}
{\partial \operatorname{vec}(\vB)^\top}
\right)^\top
\frac{\partial^2 \ell_i(\vGamma,\vzero)}
{\partial \veta_i\partial \veta_i^\top}                            \\[2pt]
&\qquad\qquad\quad \times
\frac{\partial \veta_i}
{\partial \operatorname{vec}(\vB)^\top}
\biggr]
(\Sigma_G\otimes\Sigma_P)
\biggr).
\end{aligned}
\label{vc-score-full}
\end{equation}

The first product term in \eqref{vc-score-full} is the squared-score component,
and the second summation term is the Hessian trace component. The Hessian trace
term is a centering term in the variance-component score. Following SKAT-type
variance-component tests \citep{lin1997variance}, we use the uncentered squared-score component as the test statistic.

Denote the block diagonal matrices as $\tilde{\vV}=\mbox{Diag}\left(\vV_1,\vV_2,\ldots,\vV_n\right), \tilde{\vDelta}=\mbox{Diag}\left(\Delta_1,\Delta_2,\ldots,\Delta_n\right)$.
Subsequently, by combining with the conclusions in \eqref{derivativesMARVSKAT},
the \texttt{MARV-SKAT} statistic used for testing is:
      \begin{eqnarray*}
         T_{\texttt{MARV-SKAT}}
         &=&(\mathcal{Y} - \widehat{\vmu})^{\top}\tilde{\vV}^{-1}\tilde{\vDelta}\\
         &&\times \left\{ (\vG \Sigma_{G}\vG^{\top}) \otimes \Sigma_{P} \right\} \tilde{\vDelta}\tilde{\vV}^{-1}(\mathcal{Y} - \widehat{\vmu})
        \end{eqnarray*}
        where $\widehat{\vmu}$ represents the estimated mean vector under the null hypothesis.Specifically, under the Gaussian assumption where $\vDelta_i = \mathbf{I}_{q}$, $\vV_i = \vV$, $T_{\texttt{MARV-SKAT}}$ reduced to the test statistic in \citet{dutta2019multi}.

 Under the null hypothesis, $T_{\texttt{MARV-SKAT}}$ follows a mixture of chi-squared distributions. To account for the estimation of the nuisance parameters $\vGamma$, let $\tilde{\mathbf{X}}$ be the stacked covariate design matrix for $\operatorname{vec}(\vGamma)$ and define
        \[
        \vM
        =
        \frac{\partial \vmu}{\partial\operatorname{vec}(\vGamma)^{\top}}
        =
        \tilde{\vDelta}\tilde{\mathbf{X}}.
        \]
        The corresponding working-covariance projection matrix is
        \[
        \mathbf{P}_{0}
        =
        \tilde{\vV}^{-1}
        -
        \tilde{\vV}^{-1}\vM
        \left(\vM^{\top}\tilde{\vV}^{-1}\vM\right)^{-1}
        \vM^{\top}\tilde{\vV}^{-1}.
        \]
        Given that $\vGamma$ in \eqref{multireseta} is obtained under the null model, we adjust the residuals to account for the fitted nuisance mean space. To this end, we propose substituting $\tilde{\vV}^{-1}$ in $T_{\texttt{MARV-SKAT}}$ with the projection matrix $\mathbf{P}_0$ \citep{wu2011rare}.
        The null distribution of $T_{\texttt{MARV-SKAT}}$ is approximated by $\sum \lambda_j \chi_{1, j}^2$, where $\lambda_j$s are the eigenvalues of the matrix:
        \[
        \mathbf{P}_0^{1/2} \tilde{\vDelta} [ (\vG \Sigma_{G}\vG^{\top}) \otimes \Sigma_{P} ] \tilde{\vDelta} \mathbf{P}_0^{1/2}.
        \]

\subsection{\texttt{MARV-Burden}}

The \texttt{MARV-SKAT} statistic described above is robust to heterogeneous variant effects, whereas Burden-type approaches can offer greater power when rare variants influence the trait in a consistent direction. To accommodate this, we consider two Burden-based procedures for test \eqref{multirestest} under model assumptions \eqref{multiresexponential} and \eqref{multireseta}. The first is a fixed weighted Burden test, denoted by \texttt{MARV-F-Burden}. The second is an adaptive ensemble Burden statistic, denoted by \texttt{MARV-E-Burden}, which integrates information across multiple Burden directions.

For test \eqref{multirestest}, as an extension of the Burden test, we assume $\vB=\vbeta_{1}\circ \vbeta_{0}$ where $\vbeta_{0}\in\mathbb{R}^s$ is a prespecified variant-weight vector and $\vbeta_{1}\in\mathbb{R}^{q}$ is the unknown multi-phenotype Burden effect. Here $\circ$ denotes the outer product. \eqref{multireseta} can be written as
		\begin{equation}
			\label{multiresponseBurden}
			\veta_i=\vGamma \vX_i  +(\vbeta_{0}^{\top}\vG_{i}) \vbeta_1,
		\end{equation}
the test \eqref{multirestest} becomes
		\begin{equation}
			\label{multiresBurdentest}
			H_{0}:\|\vbeta_{1}\|_2=0\;\;\text{v.s}\;\;H_{1}:\|\vbeta_{1}\|_2\neq 0.
		\end{equation}

\subsubsection{\texttt{MARV-F-Burden}}

The \texttt{MARV-F-Burden} test is implemented using the standard rare-variant Beta weighting scheme \citep{wu2011rare}:
\[
    a_j=\operatorname{BetaPDF}(\operatorname{MAF}_j;1,25),\;\;
    \vbeta_0=\frac{(a_1,\ldots,a_s)^\top}{\left\|(a_1,\ldots,a_s)^\top\right\|_2},
\]
where $\vbeta_0$ assigns larger weights to variants with lower minor allele frequencies (MAF) and downweights more common variants within the rare-variant set. Following normalization to unit Euclidean norm, which preserves the relative variant contributions. The test is most sensitive to scenarios in which the weighted causal effects operate in a common direction.

With known $\vbeta_0$, denote the log-likelihood function by $\ell(\vGamma,\vbeta_1)$, define
	\[
	I=\operatorname{E}_{\vGamma,\vbeta_1}(\nabla^2\ell(\vGamma,\vbeta_1)).
	\]
For low-dimensional $\Gamma$, the standard maximum likelihood estimator $\widehat{\vGamma}$ under the null model suffices. When $\Gamma$ is high-dimensional, however, we leverage recent methodological advances in inference for generalized linear models (GLMs) that accommodate high-dimensional nuisance parameters; key contributions to this literature include \citet{chen2023testing}, \citet{cai2023statistical}, \citet{fei2021estimation}, and \citet{Wu2020AReg}. Here, we employ the decorrelated test statistic introduced in \citet{ning2017general}. The
decorrelated score function corresponding to  \eqref{multiresBurdentest} is
	\[
	S(\vGamma,\vbeta_1)=\nabla_{\vbeta_1}\ell(\vGamma,\vbeta_1)-\nabla_{\vGamma}\ell(\vGamma,\vbeta_1)^{\top} \vW\;\text{with}\;\vW=I_{\vGamma,\vGamma}^{-1}I_{\vGamma\vbeta_1}.
	\]
	Denote
	\[
	\vI_{\vbeta_1|\vGamma}=I_{\vbeta_1,\vbeta_1}-I_{\vbeta_1,\vGamma}I_{\vGamma,\vGamma}^{-1} I_{\vGamma,\vbeta_1}.
	\]
	Under $H_0$, denote $\widehat{\vGamma}$ and $\widehat{\vbeta}_1$ as the penalized MLE. Under $H_0$, we have
	\[
	\sqrt{n} S(\widehat{\vGamma},\vzero) \rightarrow N_q(\vzero,\vI_{\vbeta_1|\vGamma}).
	\]
    The \texttt{MARV-F-Burden} statistic is
	\[
	T_{\texttt{MARV-F-Burden}}=
        nS^{\top}(\widehat{\vGamma},\vzero)
        \widehat{\vI}_{\vbeta_1|\vGamma}^{-1}
        S(\widehat{\vGamma},\vzero).
	\]
where $\widehat{\vI}_{\vbeta_1|\vGamma}=\nabla^2_{\vbeta_1,\vbeta_1}\ell(\widehat{\vGamma},\widehat{\vbeta}_1)-\nabla^2_{\vbeta_1,\vGamma}\ell(\widehat{\vGamma},\widehat{\vbeta}_1)\widehat{\vW}$. Here $\widehat{\vW}$ is an estimator of $\vW$, which can be obtained using regression techniques. The null distribution of $T_{\texttt{MARV-F-Burden}}$ is approximated by a $\chi^2_q$ distribution.

\subsubsection{\texttt{MARV-E-Burden}}

To reduce the sensitivity of the \texttt{MARV-F-Burden} statistic to the choice of $\vbeta_0$, we implement a resampling-based procedure over random nonnegative Burden directions \citep{liu2024ensemble}, denoted
\texttt{MARV-E-Burden}. This approach repeatedly samples normalized nonnegative direction vectors and combines the
corresponding \texttt{MARV-F-Burden} statistics to produce a single ensemble statistic.

Following \citet{liu2024ensemble}, define
\[
\mathcal{S}_s^{+}=\{(\omega_1,\omega_2,\ldots,\omega_s):\sum\limits_{i=1}^s\omega_i^2=1,\;\omega_i\geq 0,\;i=1,2,\ldots,s\}.
\]
Let $\vxi_i=(\xi_{i1},\xi_{i2},\ldots,\xi_{is})^{\top}$ be i.i.d from $N_p(\vzero,\vI)$, define
\[
\vomega_i=\left(\dfrac{|\xi_{i1}|}{\|\vxi_i\|},\dfrac{|\xi_{i2}|}{\|\vxi_i\|},\ldots,\dfrac{|\xi_{is}|}{\|\vxi_i\|}\right)^{\top},\;i=1,2,\ldots,B.
\]
Then $\vomega_i$ are i.i.d from $\mathcal{S}_s^{+}$.

For each direction $\vomega_i$, we compute the $T_{\texttt{MARV-F-Burden}}$ statistic with $\vbeta_0=\vomega_i$, and let $p_i$ be the corresponding $p$-value. The $T_{\texttt{MARV-E-Burden}}$ statistic is defined as the Cauchy combination statistic
\[
 T_{\texttt{MARV-E-Burden}}=\dfrac{1}{K}\sum\limits_{k=1}^K\tan\left\{(0.5-p_k)\pi\right\}.
\]
Under standard regularity conditions, the tail probability of $T_{\texttt{MARV-E-Burden}}$ is approximated by the standard Cauchy distribution \citep{liu2020cauchy}. In our implementation, $K=100$ random Burden directions are used. This ensemble statistic \texttt{MARV-E-Burden} can gain power when the true direction is unknown, but its calibration can be less stable than the \texttt{MARV-F-Burden} statistic in finite samples, as can be seen in the simulation studies.

\section{Simulation Studies}
\label{simulation}

In this section, we present an extensive numerical study to evaluate the finite sample performance of the proposed methods, \texttt{MARV-SKAT}, \texttt{MARV-F-Burden}, and \texttt{MARV-E-Burden}. For comparison, we also include several existing approaches, namely Multi-SKAT, the standard Burden, SKAT, and SKAT-O. For SKAT, Burden, and SKAT-O, the trait-specific $p$-values were aggregated according to the Cauchy combination rule. The original Multi-SKAT framework, being inherently tailored to Gaussian response variables, is not meaningful for Poisson or binomial outcomes and is therefore omitted from the baseline evaluations in these scenarios.

The reasons for excluding DeepRVAT and MultiSTAAR from our comparison are as follows. DeepRVAT is built upon a deep neural network framework, which not only requires a large volume of training data but also operates under a nonparametric modeling paradigm. MultiSTAAR is tailored for large-scale whole-genome sequencing studies, where it integrates multiple functional annotations and explicitly accounts for sample relatedness, which falls beyond the intended scope of our current study.

\subsection{Data generation}
Table \ref{tab:glm-simulation-parameters} summarizes the data settings in our simulation study. In detail, for each replicate, we generated $n=500$ independent subjects with $q=6$ phenotypes and one non-genetic covariate.

\textit{Genotypes:} Genotypes were generated from the \texttt{SKAT.haplotypes}
reference haplotypes by randomly pairing two haplotypes to form each diploid
subject, so that each genotype entry took values in $\{0,1,2\}$. Variants were
filtered to retain rare variants with MAF $\leq 0.05$, minor allele count at
least 5, and non-zero genotype variance.  The remaining variants were split into non-overlapping
windows of nominal size 100 or 200, and the two window sizes ($p$) were analyzed and
reported separately.

\textit{Covariates:} In all simulation settings, we used one continuous
covariate, $X_{i1}\sim N(0,1)$, so that $m=1$. The entries of the covariate-effect matrix $\vGamma$ in \eqref{multireseta} were independently sampled from
$\operatorname{Uniform}[-1,1]$. In the null-model fitting step, the regression design included
an intercept together with this covariate.

\textit{Distribution family for phenotypes:} We considered three distribution families for the responses. For Gaussian
outcomes, $\vY_i\sim N_q(\veta_i,\Sigma_P)$. For non-Gaussian outcomes, the models were specified through marginal distributions of the phenotype components. For Poisson outcomes,
$Y_{ij}\sim \operatorname{Poisson}\{\exp(\eta_{ij})\}$. For binomial outcomes,
$Y_{ij}\sim \operatorname{Bernoulli}\{\operatorname{logit}^{-1}(\eta_{ij})\}$.
The phenotype-covariance setting of these models was
$\Sigma_P=\mathbf{1}\mathbf{1}^{\top}+0.01 I_q$.
Since the simulation model was generated under the homogeneous kernel specification($\Sigma_P=\mathbf{1}\mathbf{1}^{\top}+0.01 I_q$), the simulation results are reported using the homogeneous MARV-SKAT kernel only. For the real-data analyses, both homogeneous and heterogeneous kernels ($\Sigma_P=I_q$) are evaluated because the true correlation structure is unknown.

\textit{Null and alternative models:} Under the null model, $\vB$ in \eqref{multireseta} is zero. Under the
alternative model, a proportion $\theta$ of variants in the tested window was
randomly selected as causal. Each causal variant was allowed to affect the
first $L=3$ phenotypes. For causal variant $j$, the effect size vector was generated
as
\[
    \vB_{1:L,j} \sim N\left(\vzero, \tau w_j^2\Sigma_{P,1:L} \right),
\]
where $w_j=\operatorname{BetaPDF}(\operatorname{MAF}_j;1,25)$ is the
rare-variant weight, $\Sigma_{P,1:L}$ is the submatrix of $\Sigma_P$ consisting of the first $L$ rows and columns. Non-causal variants had zero effects. To examine Burden-type tests under directionally aligned effects, we also considered
controlled sign-direction alternatives, varying the proportion of causal variants with concordant effect signs,  denoted by $\delta$, across levels $0$, $0.50$, $0.75$, and
$1.00$.

\begin{table}[htbp]
\small\centering
\setlength{\tabcolsep}{5pt}
\caption{Summary of parameter settings for the simulation study.}
\label{tab:glm-simulation-parameters}
\begin{tabularx}{\linewidth}{lX}
\toprule
Parameter & Value \\
\midrule
Sample size & $n=500$ \\
Number of phenotypes & $q=6$ \\
Number of covariates & $m=1$ continuous covariate, $X_{i1}\sim N(0,1)$ \\
Covariate effects & $\Gamma_{jk}\sim \operatorname{Uniform}[-1,1]$ \\
Window size & $s=100$ or $200$ rare variants \\
Variant filtering & MAF $\leq 0.05$, MAC $\geq 5$\\
Affected phenotypes & $L=3$ \\
Causal-variant proportion & $\theta\in\{0.05,0.15,0.35\}$ \\
Effect magnitude parameter & $\tau=0.03$ in Tables~\ref{tab:glm-causalprop-sensitivity-alpha005-gaussian}--\ref{tab:glm-causalprop-sensitivity-alpha005-binomial}, while sensitivity to $\tau$ is examined separately. \\
Sign-direction proportion & $\delta\in \{0, 0.50, 0.75, 1.00\}$ \\
Response families & Gaussian, Poisson, and Binomial \\
Number of replicates & 1000 per setting \\
\bottomrule
\end{tabularx}
\end{table}

\subsection{Simulation results}
\label{glm-setting}

\subsubsection{Type I error}

Table~\ref{tab:glm-window-type1-alpha005} present the empirical type I errors under the null model based on 1000 replicates. The \texttt{MARV-SKAT} and \texttt{MARV-F-Burden} statistics exhibit satisfactory calibration across all three outcome families and both window sizes. In contrast, the \texttt{MARV-E-Burden} statistic shows a mildly liberal tendency, particularly for Gaussian outcomes with a window size of 100. The baseline Multi-SKAT, Burden, SKAT, and SKAT-O procedures also show broadly acceptable type I error, although SKAT is slightly conservative for binomial outcomes.

\begin{table}[t]
\tiny\sf\centering
\setlength{\tabcolsep}{3pt}
\caption{Empirical type I error at $\alpha=0.05$}
\label{tab:glm-window-type1-alpha005}
\resizebox{\textwidth}{!}{%
\begin{tabular}{llccccccc}
\hline
Family & $s$ & \texttt{MARV-SKAT} & \texttt{MARV-F-Burden} &\texttt{MARV-E-Burden} &  Multi-SKAT & Burden & SKAT & SKAT-O \\
\hline
Gaussian & 100 & 0.038 & 0.058 & 0.085 & 0.037 & 0.056 & 0.032 & 0.050 \\
Gaussian & 200 & 0.045 & 0.048 & 0.066 & 0.039 & 0.042 & 0.046 & 0.039 \\
Poisson  & 100 & 0.057 & 0.058 & 0.070 & -- & 0.054 & 0.058 & 0.055 \\
Poisson  & 200 & 0.048 & 0.050 & 0.066 & -- & 0.043 & 0.054 & 0.054 \\
Binomial & 100 & 0.041 & 0.041 & 0.064 & -- & 0.048 & 0.027 & 0.047 \\
Binomial & 200 & 0.046 & 0.048 & 0.063 & -- & 0.038 & 0.024 & 0.041 \\
\hline
\end{tabular}
}
\end{table}

\subsubsection{Power}

Tables~\ref{tab:glm-causalprop-sensitivity-alpha005-gaussian}--\ref{tab:glm-causalprop-sensitivity-alpha005-binomial} present the results for $\theta\in\{0.05,0.15,0.35\}$, with $\tau=0.03$ and $\delta\in \{0, 0.50, 0.75, 1.00\}$. Increasing $\theta$ leads to a  substantial gain in power for \texttt{MARV-SKAT}, particularly with binomial outcomes, where the baseline methods are less powerful under sparse and mixed-direction alternatives. In contrast,  \texttt{MARV-F-Burden} performs well under Gaussian settings with same-sign alternatives, but exhibits limited power in sparse binomial scenarios, showing notable improvement only when the binomial alternatives involve a high degree of sign concordance.
The \texttt{MARV-E-Burden} frequently improves over \texttt{MARV-F-Burden}, especially when the true effect direction is not well represented by the fixed weighted direction of \texttt{MARV-F-Burden}; however, this gain should be interpreted together with its slightly inflated null calibration. Among the competitors, SKAT and SKAT-O are competitive for Gaussian outcomes and sometimes approach the power of \texttt{MARV-SKAT}, whereas the Burden test is sensitive to effect-direction heterogeneity. For Poisson outcomes, \texttt{MARV-SKAT} and the two MARV Burden procedures generally maintain high power, while the baseline Burden, SKAT, and SKAT-O tests display a less regular pattern as $\theta$ increases, reflecting the limitations of applying trait-wise tests followed by Cauchy aggregation to non-Gaussian multivariate responses.

\paragraph{Effect-strength sensitivity under sparse causal alternatives}

Tables~\ref{tab:glm-tau-sensitivity-alpha005-gaussian}--\ref{tab:glm-tau-sensitivity-alpha005-binomial} report the results for $\theta=0.05$ (sparse causal alternatives), with
$\tau\in\{0.005,0.010,0.020\}$ and $\delta\in\{0,0.50,1.00\}$. Under sparse alternatives with heterogeneous effect directions, \texttt{MARV-SKAT} outperforms \texttt{MARV-F-Burden} and exhibits increasing power as $\tau$ grows, especially for binomial outcomes. In contrast, \texttt{MARV-F-Burden} maintains rejection rates near the nominal level in sparse binomial settings, even when the effects are directionally concordant. The \texttt{MARV-E-Burden} statistic provides a visible power gain over the \texttt{MARV-F-Burden} statistic in many settings, consistent with its adaptive search over multiple nonnegative Burden directions. For binomial traits, however, \texttt{MARV-E-Burden} remains less powerful than \texttt{MARV-SKAT} under sparse causal alternatives, indicating that adaptive Burden directions do not fully compensate for variant-effect heterogeneity. The SKAT and SKAT-O tests are competitive in Gaussian settings, but
they lose power relative to \texttt{MARV-SKAT} for Poisson and binomial outcomes, where proper modeling of the response distribution becomes more important. The Burden test gains power mainly when the causal effects are directionally aligned, which is consistent with the usual behavior of Burden-type tests.

\paragraph{Effect-strength sensitivity with moderate causal proportion}

Tables~\ref{tab:glm-tau-causal015-alpha005-gaussian}--\ref{tab:glm-tau-causal015-alpha005-binomial} summarize the results for a moderate causal proportion, $\theta=0.15$, with $\tau\in\{0.010,0.020,0.030\}$ and $\delta\in \{0,0.50,0.75,1.00\}$. For Gaussian outcomes, the power of \texttt{MARV-SKAT} is already near saturation, whereas \texttt{MARV-F-Burden} exhibits clear improvements as the degree of sign alignment increases. The Multi-SKAT, SKAT, and SKAT-O methods also perform well in these Gaussian settings because their modeling assumptions are aligned with the data-generating mechanism. The Burden test shows a similar direction-alignment pattern, illustrating the expected advantage of Burden-type tests when variant effects share a common direction. Under Poisson outcomes, the proposed methods generally achieve high power, yet no straightforward monotone relationship with effect directionality is observed. The Burden, SKAT, and SKAT-O procedures are less stable in these count-outcome settings, which is consistent with the fact that they are applied trait by trait and then combined rather than fitted as a joint multivariate exponential-family test. For binomial outcomes, \texttt{MARV-SKAT} maintains consistently strong performance across settings, while \texttt{MARV-F-Burden} shows substantial gains only when the causal effects are highly concordant in direction. \texttt{MARV-E-Burden} again lies between \texttt{MARV-F-Burden} and \texttt{MARV-SKAT} in many binomial settings.

Overall, the simulation studies indicate that \texttt{MARV-SKAT} delivers robust and consistently high power across Gaussian, Poisson, and binomial outcomes, with particular strengths in settings involving heterogeneous effect directions. \texttt{MARV-F-Burden} serves as a complementary approach that performs best under strongly aligned alternatives, with its most pronounced advantage observed in the Gaussian case. For binomial outcomes, while \texttt{MARV-F-Burden} responds to complete sign concordance, it remains generally less powerful than \texttt{MARV-SKAT}. Under Poisson outcomes, the current results do not support a clear monotonic relationship between sign alignment and power gains. The adaptive \texttt{MARV-E-Burden} can exhibit substantial power in certain scenarios, but its null behavior is less well controlled; consequently, it is not considered the primary Burden-type benchmark in our evaluation. The competing methods provide useful reference points but also highlight the need for the proposed multivariate exponential-family framework. For Gaussian outcomes, Multi-SKAT, SKAT, and SKAT-O are often competitive because their working assumptions are close to the data-generating model. In contrast, for Poisson and binomial outcomes, the  Multi-SKAT method is not applicable, and the single-trait Burden, SKAT, and SKAT-O procedures rely on trait-wise tests followed by Cauchy aggregation. These methods do not directly model the joint non-Gaussian mean structure across traits. The simulations therefore show two complementary messages: \texttt{MARV-SKAT} is the most robust option across outcome families and effect patterns, whereas Burden-type methods, including \texttt{MARV-F-Burden}, \texttt{MARV-E-Burden}, and the Burden test, are most useful when the rare-variant effects are sufficiently directionally concordant.

\section{Real Data Analysis}
\label{sec:real-data}

\subsection{ICD-based binary-trait analysis in the UK Biobank}

We carried out a binary-trait analysis of four
cardiometabolic phenotypes derived by International Classification of Diseases (ICD) diagnosis codes: hypertension (I10), diabetes (E10-E14), acute myocardial infarction (I21), and atherosclerotic heart disease (I25.1). The ICD-based binary-trait analysis used a set of 20,000 white British participants from UK Biobank including 10,628 hypertension cases, 3,111 diabetes cases, 1,216 acute myocardial infarction cases, and 2,499 atherosclerotic heart disease cases. Our analysis focuses on the phenotype-guided 100-gene cardiometabolic candidate panel. For each gene, variants were extracted from the gene body with a $\pm 10$ kb extension. In the primary analysis, we included variants with a MAF $\le 0.01$; for a secondary sensitivity analysis targeting low-frequency variants, we applied a threshold of MAF $\le 0.05$. In all models, we included sex, age, and the first five genetic principal components as the variables in $\vX$.

Across the 100 genes, 48,889 variant entries
were available before MAF filtering. The MAF $\le 0.01$ analysis retained
32,666 tested variants, with gene-level variant counts ranging from 61
to 2990. The MAF $\le 0.05$ analysis retained 37,804 tested variants,
with gene-level variant counts ranging from 86 to 3369.
For each MAF threshold, we
fitted seven gene-based tests: \texttt{MARV-SKAT} Hom ($\Sigma_P=\mathbf{1}\mathbf{1}^{\top}+0.01 I_q$),
\texttt{MARV-SKAT} Het ($\Sigma_P=I_q$), \texttt{MARV-F-Burden},
\texttt{MARV-E-Burden}, Burden, SKAT, and SKAT-O.
Both homogeneous and heterogeneous kernels are included in the real-data analyses to provide a comprehensive assessment under an unknown correlation structure.

\begin{figure}[htbp]
\centering
\includegraphics[width=0.8\textwidth]{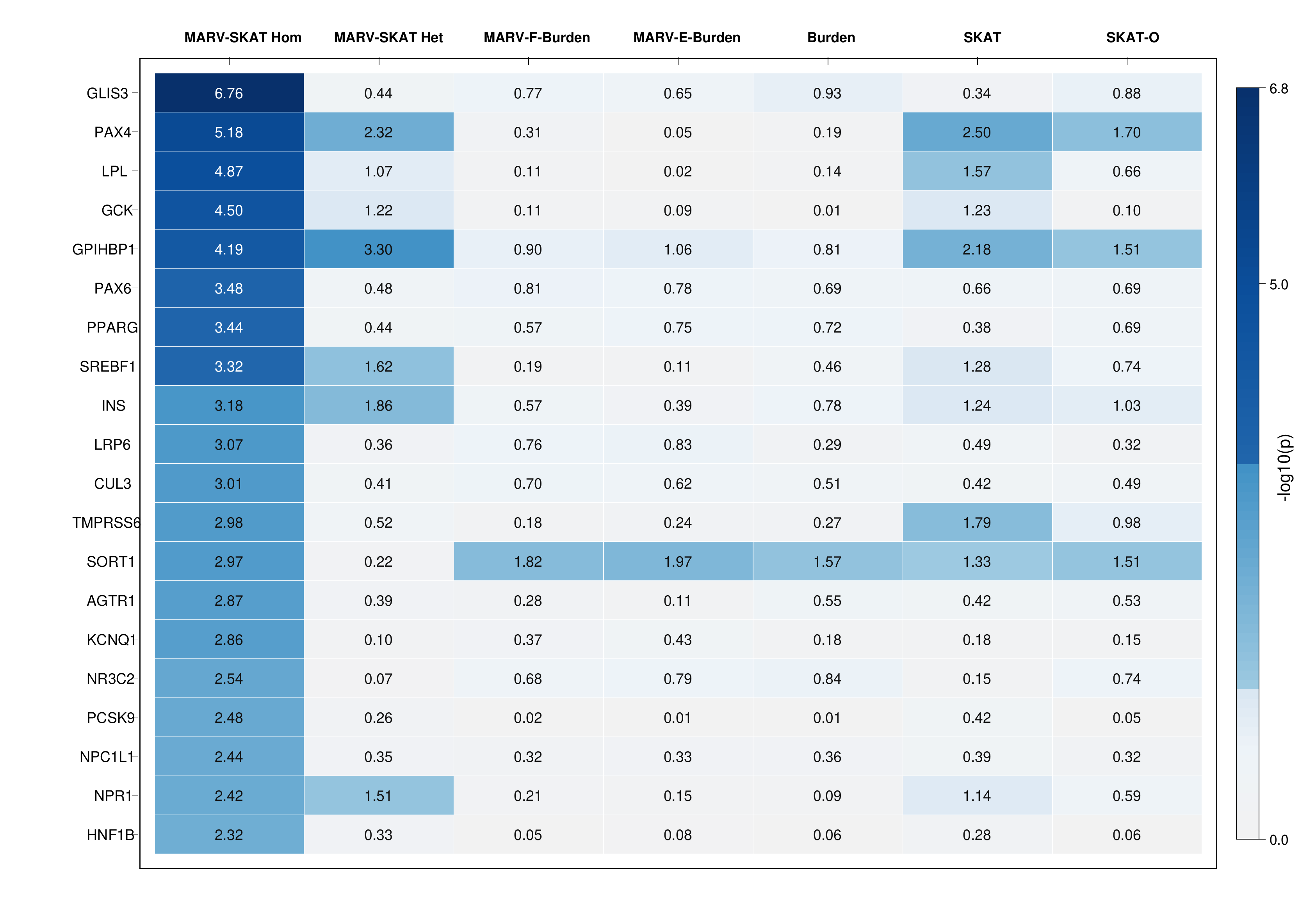}
\caption{Heatmap of $-\log_{10}(p)$ values for the 20,000 ICD-based
binary-trait analysis under MAF $\le 0.01$. Cells show
$-\log_{10}(p)$ values for the retained methods.}
\label{fig:4}
\end{figure}

\begin{figure}[htbp]
\centering
\includegraphics[width=0.8\textwidth]{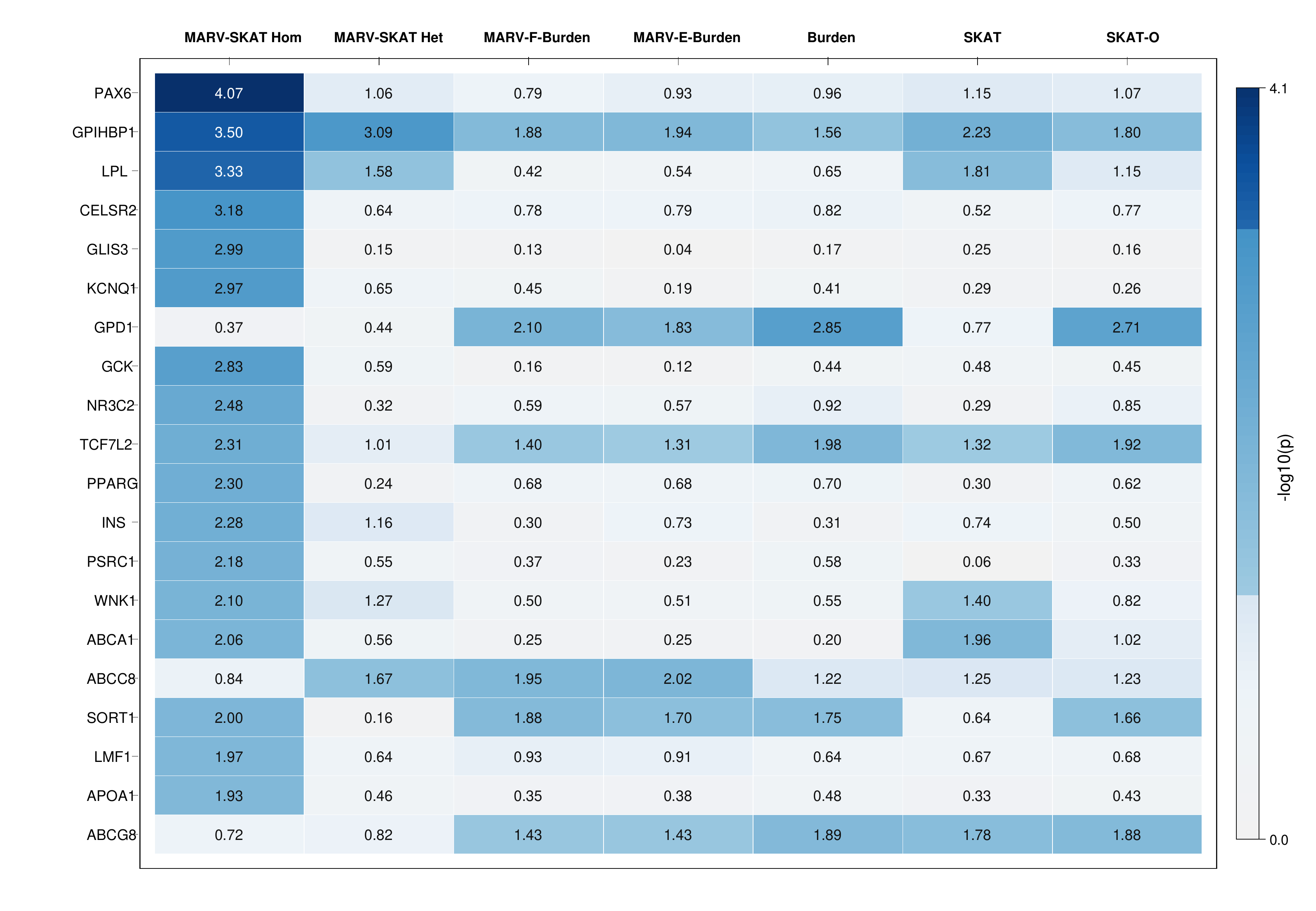}
\caption{Heatmap of $-\log_{10}(p)$ values for the 20,000 ICD-based
binary-trait analysis under MAF $\le 0.05$. Cells show
$-\log_{10}(p)$ values for the retained methods.}
\label{fig:5}
\end{figure}

Figures~\ref{fig:4} and
\ref{fig:5} display the gene-based $p$-value
patterns for 20 selected genes from the ICD analysis. The displayed genes span several cardiometabolic pathways represented in the panel, including
glycemic-regulation genes such as \textit{GLIS3}, \textit{PAX4},
\textit{GCK}, \textit{PAX6}, \textit{INS}, \textit{KCNQ1}, and
\textit{TCF7L2} \citep{scott2012glycemic,mahajan2018t2d}; lipid-related genes such as \textit{LPL},
\textit{GPIHBP1}, \textit{SORT1}, \textit{PCSK9}, \textit{NPC1L1},
\textit{APOA1}, and \textit{ABCG8}
\citep{willer2013discovery,liu2017exome,do2015ldlr}; and blood pressure or renal
regulation genes such as \textit{AGTR1}, \textit{NR3C2},
\textit{WNK1}, and \textit{NPR1} \citep{ehret2016bloodpressure}.
Several displayed genes also have established roles across more than one
cardiometabolic phenotype class. For example, \textit{LPL},
\textit{GPIHBP1}, \textit{SORT1}, and \textit{PCSK9} connect lipid
metabolism with coronary or atherosclerotic disease, whereas
\textit{GCK}, \textit{KCNQ1}, and \textit{TCF7L2} are implicated in
glycemic regulation and type 2 diabetes
\citep{willer2013discovery,liu2017exome,do2015ldlr,scott2012glycemic,mahajan2018t2d}.
In our results, this is reflected as a multivariate gene-level
association pattern, with genes such as \textit{LPL}, \textit{GPIHBP1},
\textit{GLIS3}, \textit{GCK}, \textit{KCNQ1}, and \textit{NR3C2}
appearing among the displayed genes under both MAF thresholds. This
should be interpreted as joint gene-level evidence rather than disease-specific evidence for a particular pair of ICD traits, because
the current output stores joint gene-level $p$-values rather than separate
$p$-values for each disease.
The method-level summary is reported in
Table~\ref{tab:realdata-icd-method-counts}.

Under MAF $\le 0.01$, \texttt{MARV-SKAT} with a homogenesous kernel detected 49 of the 100
completed genes at the nominal 0.05 level and 8 genes after Bonferroni
correction over the 100-gene panel. The \texttt{MARV-F-Burden}, \texttt{MARV-E-Burden}, the Burden, SKAT, and SKAT-O tests produced fewer nominal
findings and no Bonferroni-significant genes under this threshold. This pattern
suggests that, for these ICD-derived binary phenotypes, the detectable
gene-level signal is better captured by a homogeneous cross-trait kernel
than by heterogeneous-kernel or burden-type aggregation.

Under MAF $\le 0.05$, \texttt{MARV-SKAT} with a homogeneous kernel detected 39 of the 100
completed genes at the nominal level and 3 genes after Bonferroni
correction. The remaining methods had nominal findings but no
Bonferroni-significant genes.
Thus, relaxing the MAF threshold
introduced additional low-frequency variants but did not increase the
number of Bonferroni-significant findings in the ICD analysis. Compared
with the cardiometabolic trait analysis, where SKAT, SKAT-O,
and the heterogeneous \texttt{MARV-SKAT} kernel were more comparable, the results show a more concentrated advantage of the homogeneous
\texttt{MARV-SKAT} kernel. This difference is consistent with the binary-trait design, in which the four ICD-derived phenotypes may
share broader cardiometabolic disease components.

Overall, the ICD-based binary-trait analysis therefore shows the
proposed multivariate framework can capture cross-phenotype rare-variant association patterns that are weaker under single-trait aggregation procedures.

\begin{table}[htbp]
\small\centering
\setlength{\tabcolsep}{4pt}
\caption{Numbers of genes detected by each retained method in the 20,000
case-enriched ICD-based binary-trait analysis. Bonferroni correction
uses $0.05/100=5.0\times 10^{-4}$.}
\label{tab:realdata-icd-method-counts}
\begin{tabular}{llcc}
\toprule
MAF threshold & Method &
$p<0.05$ &
$p<0.05/100$ \\
\midrule
0.01 & \texttt{MARV-SKAT} Hom & 49 & 8 \\
0.01 & \texttt{MARV-SKAT} Het & 5 & 0 \\
0.01 & \texttt{MARV-F-Burden} & 7 & 0 \\
0.01 & \texttt{MARV-E-Burden} & 6 & 0 \\
0.01 & Burden & 3 & 0 \\
0.01 & SKAT & 6 & 0 \\
0.01 & SKAT-O & 5 & 0 \\
\midrule
0.05 & \texttt{MARV-SKAT} Hom & 39 & 3 \\
0.05 & \texttt{MARV-SKAT} Het & 6 & 0 \\
0.05 & \texttt{MARV-F-Burden} & 7 & 0 \\
0.05 & \texttt{MARV-E-Burden} & 7 & 0 \\
0.05 & Burden & 7 & 0 \\
0.05 & SKAT & 6 & 0 \\
0.05 & SKAT-O & 7 & 0 \\
\bottomrule
\end{tabular}
\end{table}

\subsection{Cardiometabolic trait analysis in the UK Biobank}

The data in this analysis consist of 20,000 white British participants
from UK Biobank with genotype data and six continuous cardiometabolic
phenotypes: systolic blood pressure, diastolic blood pressure, HDL
cholesterol, LDL cholesterol, triglycerides after logarithmic
transformation, denoted by $\log(\mathrm{TG})$, and glycated
hemoglobin. We analyzed the same 100-gene cardiometabolic panel used in ICD-based binary-trait analysis.
In all fitted models, we used sex, age, and the first five genetic principal components as the covariate variables.

\begin{figure}[htbp]
\centering
\includegraphics[width=0.8\textwidth]{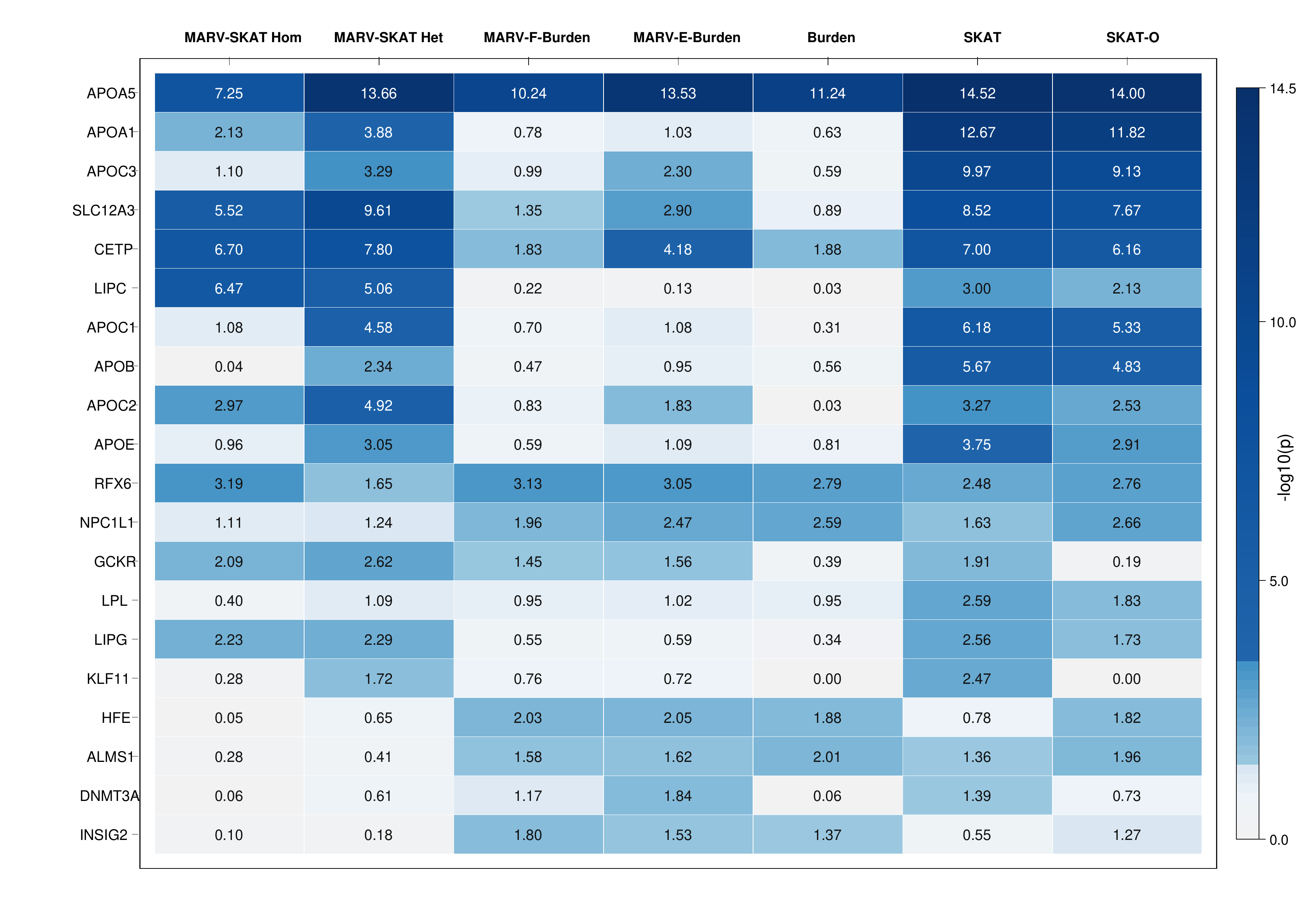}
\caption{Top 20 gene-level signals in the 20,000 white British continuous
cardiometabolic-trait analysis under MAF $\le 0.01$. Cells show
$-\log_{10}(p)$ values for the retained methods.}
\label{fig:realdata-continuous-maf001}
\end{figure}

\begin{figure}[htbp]
\centering
\includegraphics[width=0.8\textwidth]{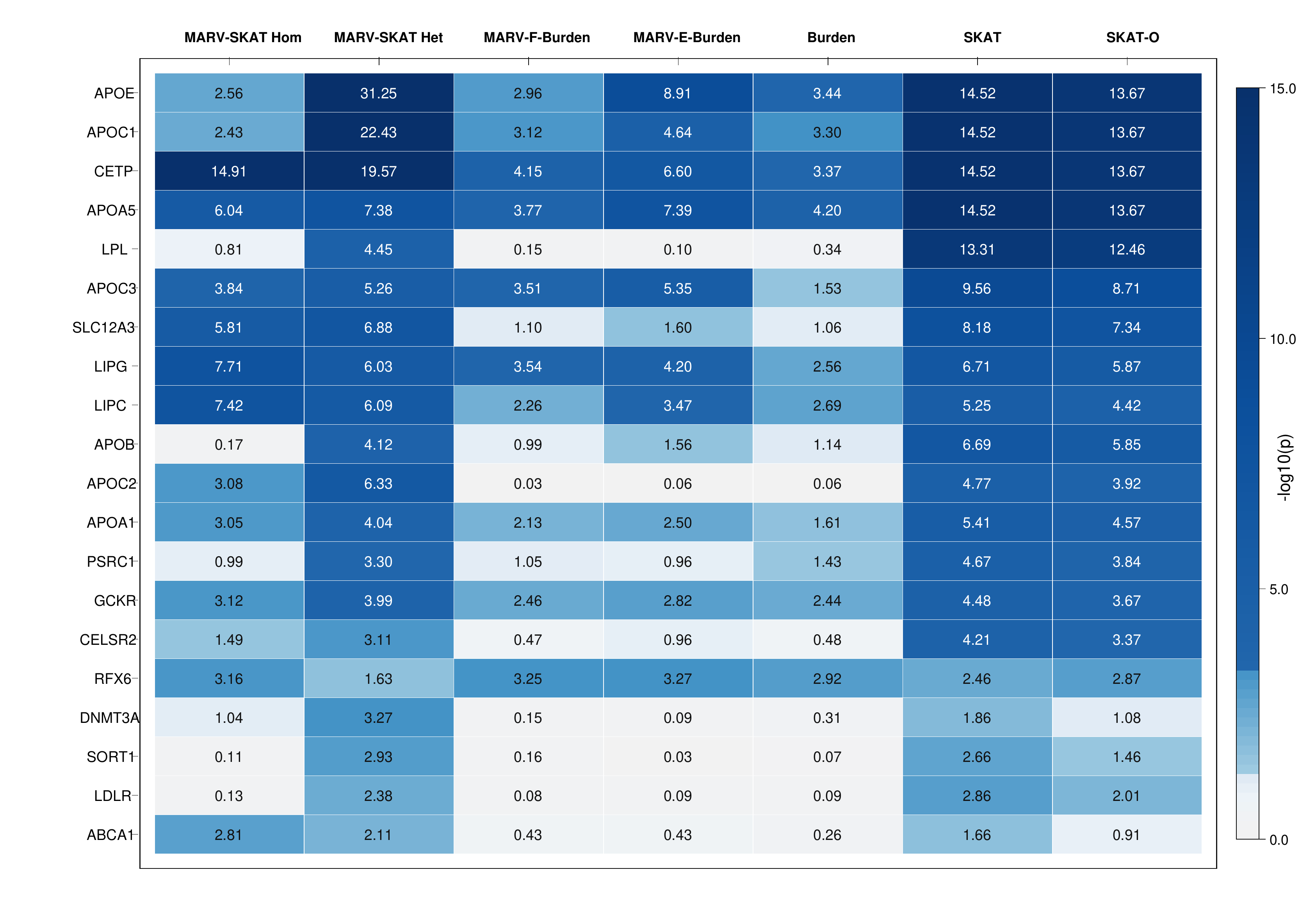}
\caption{Top 20 gene-level signals in the 20,000 white British continuous
cardiometabolic-trait analysis under MAF $\le 0.05$. Cells show
$-\log_{10}(p)$ values for the retained methods.}
\label{fig:realdata-continuous-maf005}
\end{figure}

Figures~\ref{fig:realdata-continuous-maf001} and
\ref{fig:realdata-continuous-maf005} show the result of 20 gene from the most significant gene-level signals
from the two MAF thresholds. Under MAF $\le 0.01$, SKAT detected the
largest number of genes at the nominal 0.05 level (25 genes) and
8 genes after Bonferroni correction over the 100 genes. The
heterogeneous \texttt{MARV-SKAT} kernel detected 18 nominal genes and
7 Bonferroni-significant genes, while SKAT-O detected 19 nominal genes
and 7 Bonferroni-significant genes (Table~\ref{tab:realdata-method-counts}).
The strongest
signals for the proposed method were observed at \textit{SLC12A3}
($p=2.47\times 10^{-10}$ by \texttt{MARV-SKAT} Het),
\textit{CETP} ($p=1.59\times 10^{-8}$ by \texttt{MARV-SKAT} Het, and
\textit{LIPC} ($p=3.39\times 10^{-7}$ by \texttt{MARV-SKAT} Hom).

The sensitivity analysis with MAF $\le 0.05$ yielded stronger and more
numerous associations. SKAT and the heterogeneous \texttt{MARV-SKAT}
kernel each detected 28 genes at the nominal 0.05 level; after
Bonferroni correction, SKAT and SKAT-O each detected 15 genes, and
\texttt{MARV-SKAT} Het detected 14 genes. The leading signals under
this threshold were \textit{APOE} ($p=5.61\times 10^{-32}$ by
\texttt{MARV-SKAT} Het), \textit{APOC1} ($p=3.75\times 10^{-23}$ by
\texttt{MARV-SKAT} Het), and \textit{CETP} ($p=2.71\times 10^{-20}$ by
\texttt{MARV-SKAT} Het). The homogeneous
\texttt{MARV-SKAT} kernel also identified strong signals at
\textit{LIPG} ($p=1.94\times 10^{-8}$) and \textit{LIPC}
($p=3.79\times 10^{-8}$). These results indicate that the proposed
MARV tests are competitive with established single-trait gene-based
procedures, while also providing kernels that can distinguish shared and
heterogeneous cross-trait rare-variant patterns.

These findings are consistent with the known genetic architecture of
cardiometabolic traits. Large genetic studies have established lipid
measurements, blood pressure, and glycemic traits as heritable
cardiometabolic phenotypes. The strongest signals in this analysis were
concentrated in lipid-related loci, including apolipoprotein, lipase,
lipid-transfer, and LDL receptor pathway genes
\citep{willer2013discovery,liu2017exome}. In particular, exome-wide and
sequencing studies have implicated rare or low-frequency variants in
genes such as \textit{LDLR}, \textit{APOA5}, \textit{LPL},
\textit{APOB}, \textit{PCSK9},\textit{CETP}, and \textit{APOE}
\citep{liu2017exome,do2015ldlr}. The UK Biobank analysis therefore
provides a real-data illustration in which MARV remains well aligned
with established cardiometabolic biology while adding a multivariate
view of how rare-variant signals are distributed across six correlated quantitative phenotypes.

\begin{table}[htbp]
\small\centering
\setlength{\tabcolsep}{4pt}
\caption{Numbers of genes detected by each retained method in the 20,000
white British continuous cardiometabolic-trait analysis. Bonferroni correction
uses $0.05/100=5.0\times 10^{-4}$.}
\label{tab:realdata-method-counts}
\begin{tabular}{llcc}
\toprule
MAF threshold & Method &
$p<0.05$ &
$p<0.05/100$ \\
\midrule
0.01 & \texttt{MARV-SKAT} Hom & 12 & 4 \\
 & \texttt{MARV-SKAT} Het & 18 & 7 \\
 & \texttt{MARV-F-Burden} & 9 & 1 \\
 & \texttt{MARV-E-Burden} & 13 & 2 \\
 & Burden & 10 & 1 \\
 & SKAT & 25 & 8 \\
 & SKAT-O & 19 & 7 \\
\midrule
0.05 & \texttt{MARV-SKAT} Hom & 18 & 6 \\
 & \texttt{MARV-SKAT} Het & 28 & 14 \\
 & \texttt{MARV-F-Burden} & 16 & 4 \\
 & \texttt{MARV-E-Burden} & 17 & 7 \\
 & Burden & 18 & 3 \\
 & SKAT & 28 & 15 \\
 & SKAT-O & 25 & 15 \\
\bottomrule
\end{tabular}
\end{table}

\section{Discussion}

In this paper, we introduced \texttt{MARV}, which aims to detect rare variant effects by jointly modeling multiple traits beyond the multivariate Gaussian distribution within a multidimensional generalized linear regression framework. Our approach allows for multiple discrete outcomes, such as multivariate binary or count data. Currently, we focus on detecting the effects of rare variants on the means of multiple traits whose distribution can be modeled via a multi-dimensional exponential distribution. Future directions may include considering mixed-type traits, where continuous, ordinal, and categorical variables occur simultaneously. Another direction is to identify informative rare variants that may affect the interrelationships among multiple traits.

\section*{Author Contributions}

Ke Yu and Tianmei Niu conducted the literature review and completed the derivation of all mathematical formulas. Tianmei Niu performed all numerical simulations and real data analyses, and jointly prepared the initial manuscript draft with Ke Yu. Shan Luo and Shiyang Ma formulated the research problem and proposed the statistical methodologies, supervised the overall project, and critically revised the manuscript to ensure its accuracy and integrity. All authors have approved the final manuscript.

\section*{Acknowledgments}

The authors gratefully acknowledge funds from the National Natural Science Foundation of China (NSFC No. 12571310) and the Fundamental Research Funds for the Central Universities (No. YG2024QNA31). This research was conducted using the UK Biobank Resource under Application Number 349052.

\section*{Financial Disclosure}

None reported.

\section*{Conflicts of Interest}

The authors declare no conflicts of interest.

\bibliographystyle{marvrefs}
\bibliography{references}
\clearpage
\appendix
\section{Additional simulation results}
\label{app:simulation}
\setcounter{table}{0}
\renewcommand{\thetable}{\Alph{section}\arabic{table}}
\renewcommand{\theHtable}{appendix.\Alph{section}.\arabic{table}}

\begin{table}[!htbp]
\centering
\caption{Empirical power at $\alpha=0.05$ for Gaussian outcomes in the causal-variant proportion sensitivity analysis with $\tau=0.03$. $\delta$ is the fraction of causal effects constrained to share one direction.}
\label{tab:glm-causalprop-sensitivity-alpha005-gaussian}
\scriptsize
\setlength{\tabcolsep}{1pt}
\begin{tabular*}{\linewidth}{@{\extracolsep{\fill}}lccccccccc@{}}
\hline
$\delta$ & $s$ & $\theta$ & \texttt{MARV-SKAT} & \texttt{MARV-F-Burden} &\texttt{MARV-E-Burden} & Multi-SKAT & Burden & SKAT & SKAT-O
\\
\hline
0 & 100 & 0.05 & 0.895 & 0.585 & 0.995 & 0.875 & 0.210 & 0.940 & 0.880
\\
0 & 100 & 0.15 & 1.000 & 0.715 & 1.000 & 1.000 & 0.440 & 1.000 & 1.000
\\
0 & 100 & 0.35 & 1.000 & 0.710 & 1.000 & 1.000 & 0.380 & 1.000 & 1.000
\\
0 & 200 & 0.05 & 0.930 & 0.570 & 0.995 & 0.915 & 0.215 & 0.955 & 0.950
\\
0 & 200 & 0.15 & 1.000 & 0.735 & 1.000 & 1.000 & 0.410 & 1.000 & 1.000
\\
0 & 200 & 0.35 & 1.000 & 0.805 & 1.000 & 1.000 & 0.425 & 1.000 & 1.000
\\
\hline
0.50 & 100 & 0.05 & 0.900 & 0.540 & 1.000 & 0.880 & 0.290 & 0.965 & 0.920
\\
0.50 & 100 & 0.15 & 1.000 & 0.860 & 1.000 & 1.000 & 0.580 & 1.000 & 1.000
\\
0.50 & 100 & 0.35 & 1.000 & 0.945 & 1.000 & 1.000 & 0.845 & 1.000 & 1.000
\\
0.50 & 200 & 0.05 & 0.975 & 0.590 & 0.990 & 0.960 & 0.285 & 0.955 & 0.950
\\
0.50 & 200 & 0.15 & 1.000 & 0.785 & 1.000 & 1.000 & 0.565 & 1.000 & 1.000
\\
0.50 & 200 & 0.35 & 1.000 & 0.925 & 1.000 & 1.000 & 0.825 & 1.000 & 1.000
\\
\hline
0.75 & 100 & 0.05 & 0.915 & 0.650 & 0.990 & 0.910 & 0.325 & 0.945 & 0.910
\\
0.75 & 100 & 0.15 & 1.000 & 0.920 & 1.000 & 1.000 & 0.790 & 1.000 & 1.000
\\
0.75 & 100 & 0.35 & 1.000 & 0.990 & 1.000 & 1.000 & 0.975 & 1.000 & 1.000
\\
0.75 & 200 & 0.05 & 0.930 & 0.640 & 0.995 & 0.935 & 0.340 & 0.935 & 0.930
\\
0.75 & 200 & 0.15 & 1.000 & 0.930 & 1.000 & 1.000 & 0.780 & 1.000 & 1.000
\\
0.75 & 200 & 0.35 & 1.000 & 0.985 & 1.000 & 1.000 & 0.980 & 1.000 & 1.000
\\
\hline
1.00 & 100 & 0.05 & 0.910 & 0.760 & 1.000 & 0.915 & 0.465 & 0.960 & 0.920
\\
1.00 & 100 & 0.15 & 1.000 & 1.000 & 1.000 & 1.000 & 0.985 & 1.000 & 1.000
\\
1.00 & 100 & 0.35 & 1.000 & 1.000 & 1.000 & 1.000 & 1.000 & 1.000 & 1.000
\\
1.00 & 200 & 0.05 & 0.880 & 0.795 & 1.000 & 0.845 & 0.385 & 0.955 & 0.930
\\
1.00 & 200 & 0.15 & 1.000 & 0.995 & 1.000 & 1.000 & 0.985 & 1.000 & 1.000
\\
1.00 & 200 & 0.35 & 1.000 & 1.000 & 1.000 & 1.000 & 1.000 & 1.000 & 1.000
\\
\hline
\end{tabular*}
\end{table}
\begin{table}[!htbp]
\centering
\caption{Empirical power at $\alpha=0.05$ for Poisson outcomes in the causal-variant proportion sensitivity analysis with $\tau=0.03$. $\delta$ is the fraction of causal effects constrained to share one direction.}
\label{tab:glm-causalprop-sensitivity-alpha005-poisson}
\scriptsize
\setlength{\tabcolsep}{1pt}
\begin{tabular*}{\linewidth}{@{\extracolsep{\fill}}lccccccccc@{}}
\hline
$\delta$ & $s$ & $\theta$ & \texttt{MARV-SKAT} & \texttt{MARV-F-Burden} &\texttt{MARV-E-Burden} & Multi-SKAT & Burden & SKAT & SKAT-O
\\
\hline
0 & 100 & 0.05 & 0.940 & 0.725 & 0.809 & -- & 0.570 & 0.415 & 0.700
\\
0 & 100 & 0.15 & 1.000 & 0.975 & 1.000 & -- & 0.490 & 0.165 & 0.525
\\
0 & 100 & 0.35 & 1.000 & 1.000 & 1.000 & -- & 0.190 & 0.065 & 0.175
\\
0 & 200 & 0.05 & 0.895 & 0.670 & 0.760 & -- & 0.520 & 0.415 & 0.680
\\
0 & 200 & 0.15 & 1.000 & 0.955 & 1.000 & -- & 0.565 & 0.205 & 0.615
\\
0 & 200 & 0.35 & 1.000 & 0.995 & 1.000 & -- & 0.225 & 0.070 & 0.235
\\
\hline
0.50 & 100 & 0.05 & 0.925 & 0.680 & 0.791 & -- & 0.525 & 0.475 & 0.710
\\
0.50 & 100 & 0.15 & 1.000 & 0.920 & 0.989 & -- & 0.455 & 0.255 & 0.540
\\
0.50 & 100 & 0.35 & 1.000 & 0.985 & 1.000 & -- & 0.285 & 0.105 & 0.305
\\
0.50 & 200 & 0.05 & 0.905 & 0.670 & 0.772 & -- & 0.520 & 0.515 & 0.700
\\
0.50 & 200 & 0.15 & 1.000 & 0.945 & 0.988 & -- & 0.510 & 0.220 & 0.560
\\
0.50 & 200 & 0.35 & 1.000 & 1.000 & 1.000 & -- & 0.370 & 0.080 & 0.360
\\
\hline
0.75 & 100 & 0.05 & 0.915 & 0.690 & 0.804 & -- & 0.515 & 0.455 & 0.675
\\
0.75 & 100 & 0.15 & 1.000 & 0.915 & 0.983 & -- & 0.540 & 0.280 & 0.630
\\
0.75 & 100 & 0.35 & 1.000 & 0.975 & 1.000 & -- & 0.380 & 0.180 & 0.405
\\
0.75 & 200 & 0.05 & 0.850 & 0.630 & 0.691 & -- & 0.465 & 0.375 & 0.620
\\
0.75 & 200 & 0.15 & 1.000 & 0.920 & 0.983 & -- & 0.450 & 0.355 & 0.555
\\
0.75 & 200 & 0.35 & 1.000 & 0.980 & 1.000 & -- & 0.360 & 0.200 & 0.390
\\
\hline
1.00 & 100 & 0.05 & 0.805 & 0.620 & 0.688 & -- & 0.405 & 0.305 & 0.480
\\
1.00 & 100 & 0.15 & 0.995 & 0.925 & 0.982 & -- & 0.545 & 0.545 & 0.620
\\
1.00 & 100 & 0.35 & 1.000 & 1.000 & 1.000 & -- & 0.540 & 0.535 & 0.535
\\
1.00 & 200 & 0.05 & 0.800 & 0.545 & 0.611 & -- & 0.360 & 0.345 & 0.475
\\
1.00 & 200 & 0.15 & 0.995 & 0.935 & 0.982 & -- & 0.495 & 0.495 & 0.565
\\
1.00 & 200 & 0.35 & 1.000 & 1.000 & 1.000 & -- & 0.525 & 0.515 & 0.530
\\
\hline
\end{tabular*}
\end{table}
\begin{table}[!htbp]
\centering
\caption{Empirical power at $\alpha=0.05$ for Binomial outcomes in the causal-variant proportion sensitivity analysis with $\tau=0.03$. $\delta$ is the fraction of causal effects constrained to share one direction.}
\label{tab:glm-causalprop-sensitivity-alpha005-binomial}
\scriptsize
\setlength{\tabcolsep}{1pt}
\begin{tabular*}{\linewidth}{@{\extracolsep{\fill}}lccccccccc@{}}
\hline
$\delta$ & $s$ & $\theta$ & \texttt{MARV-SKAT} & \texttt{MARV-F-Burden} &\texttt{MARV-E-Burden} & Multi-SKAT & Burden & SKAT & SKAT-O
\\
\hline
0 & 100 & 0.05 & 0.430 & 0.060 & 0.110 & -- & 0.070 & 0.160 & 0.080
\\
0 & 100 & 0.15 & 0.965 & 0.085 & 0.290 & -- & 0.100 & 0.890 & 0.710
\\
0 & 100 & 0.35 & 1.000 & 0.190 & 0.465 & -- & 0.240 & 1.000 & 1.000
\\
0 & 200 & 0.05 & 0.375 & 0.050 & 0.090 & -- & 0.040 & 0.220 & 0.105
\\
0 & 200 & 0.15 & 0.965 & 0.105 & 0.280 & -- & 0.090 & 0.900 & 0.700
\\
0 & 200 & 0.35 & 1.000 & 0.200 & 0.465 & -- & 0.205 & 1.000 & 1.000
\\
\hline
0.50 & 100 & 0.05 & 0.470 & 0.055 & 0.125 & -- & 0.060 & 0.165 & 0.085
\\
0.50 & 100 & 0.15 & 0.975 & 0.225 & 0.450 & -- & 0.195 & 0.920 & 0.745
\\
0.50 & 100 & 0.35 & 1.000 & 0.605 & 0.860 & -- & 0.630 & 1.000 & 1.000
\\
0.50 & 200 & 0.05 & 0.420 & 0.080 & 0.145 & -- & 0.105 & 0.180 & 0.150
\\
0.50 & 200 & 0.15 & 0.955 & 0.200 & 0.430 & -- & 0.225 & 0.880 & 0.695
\\
0.50 & 200 & 0.35 & 1.000 & 0.605 & 0.845 & -- & 0.630 & 1.000 & 1.000
\\
\hline
0.75 & 100 & 0.05 & 0.475 & 0.115 & 0.150 & -- & 0.110 & 0.215 & 0.145
\\
0.75 & 100 & 0.15 & 0.980 & 0.355 & 0.605 & -- & 0.330 & 0.910 & 0.780
\\
0.75 & 100 & 0.35 & 1.000 & 0.885 & 0.970 & -- & 0.890 & 1.000 & 1.000
\\
0.75 & 200 & 0.05 & 0.370 & 0.085 & 0.185 & -- & 0.125 & 0.170 & 0.145
\\
0.75 & 200 & 0.15 & 0.960 & 0.380 & 0.585 & -- & 0.410 & 0.895 & 0.750
\\
0.75 & 200 & 0.35 & 1.000 & 0.895 & 0.965 & -- & 0.915 & 1.000 & 1.000
\\
\hline
1.00 & 100 & 0.05 & 0.460 & 0.110 & 0.185 & -- & 0.115 & 0.200 & 0.160
\\
1.00 & 100 & 0.15 & 0.960 & 0.700 & 0.855 & -- & 0.670 & 0.870 & 0.875
\\
1.00 & 100 & 0.35 & 1.000 & 1.000 & 1.000 & -- & 1.000 & 1.000 & 1.000
\\
1.00 & 200 & 0.05 & 0.485 & 0.090 & 0.185 & -- & 0.100 & 0.215 & 0.145
\\
1.00 & 200 & 0.15 & 0.925 & 0.600 & 0.850 & -- & 0.585 & 0.790 & 0.810
\\
1.00 & 200 & 0.35 & 1.000 & 1.000 & 1.000 & -- & 1.000 & 1.000 & 1.000
\\
\hline
\end{tabular*}
\end{table}
\begin{table}[!htbp]
\centering
\caption{Empirical power at $\alpha=0.05$ for Gaussian outcomes in the effect-strength sensitivity analysis with $\theta=0.05$. $\delta$ is the fraction of causal effects constrained to share one direction.}
\label{tab:glm-tau-sensitivity-alpha005-gaussian}
\scriptsize
\setlength{\tabcolsep}{1pt}
\begin{tabular*}{\linewidth}{@{\extracolsep{\fill}}lccccccccc@{}}
\hline
$\delta$ & $s$ & $\tau$ & \texttt{MARV-SKAT} & \texttt{MARV-F-Burden} &\texttt{MARV-E-Burden} & Multi-SKAT & Burden & SKAT & SKAT-O \\
\hline
0 & 100 & 0.005 & 0.795 & 0.475 & 0.940 & 0.820 & 0.100 & 0.590 & 0.480 \\
0 & 100 & 0.010 & 0.795 & 0.530 & 0.960 & 0.820 & 0.130 & 0.745 & 0.700 \\
0 & 100 & 0.020 & 0.850 & 0.580 & 0.975 & 0.850 & 0.165 & 0.875 & 0.830 \\
0 & 200 & 0.005 & 0.835 & 0.460 & 0.955 & 0.825 & 0.120 & 0.600 & 0.495 \\
0 & 200 & 0.010 & 0.840 & 0.490 & 0.970 & 0.830 & 0.155 & 0.865 & 0.730 \\
0 & 200 & 0.020 & 0.890 & 0.520 & 0.985 & 0.870 & 0.220 & 0.930 & 0.915 \\
\hline
0.50 & 100 & 0.005 & 0.800 & 0.470 & 0.980 & 0.830 & 0.150 & 0.615 & 0.505 \\
0.50 & 100 & 0.010 & 0.825 & 0.490 & 1.000 & 0.835 & 0.205 & 0.800 & 0.735 \\
0.50 & 100 & 0.020 & 0.865 & 0.530 & 1.000 & 0.870 & 0.275 & 0.915 & 0.875 \\
0.50 & 200 & 0.005 & 0.795 & 0.470 & 0.985 & 0.825 & 0.115 & 0.675 & 0.580 \\
0.50 & 200 & 0.010 & 0.840 & 0.480 & 0.990 & 0.845 & 0.165 & 0.845 & 0.780 \\
0.50 & 200 & 0.020 & 0.900 & 0.550 & 0.995 & 0.890 & 0.255 & 0.930 & 0.920 \\
\hline
1.00 & 100 & 0.005 & 0.785 & 0.720 & 0.985 & 0.845 & 0.140 & 0.625 & 0.545 \\
1.00 & 100 & 0.010 & 0.780 & 0.750 & 0.995 & 0.825 & 0.260 & 0.800 & 0.725 \\
1.00 & 100 & 0.020 & 0.855 & 0.750 & 0.995 & 0.870 & 0.375 & 0.910 & 0.870 \\
1.00 & 200 & 0.005 & 0.790 & 0.725 & 0.995 & 0.800 & 0.140 & 0.570 & 0.485 \\
1.00 & 200 & 0.010 & 0.815 & 0.745 & 1.000 & 0.820 & 0.215 & 0.790 & 0.715 \\
1.00 & 200 & 0.020 & 0.870 & 0.760 & 1.000 & 0.845 & 0.325 & 0.910 & 0.870 \\
\hline
\end{tabular*}
\end{table}
\begin{table}[!htbp]
\centering
\caption{Empirical power at $\alpha=0.05$ for Poisson outcomes in the effect-strength sensitivity analysis with $\theta=0.05$. $\delta$ is the fraction of causal effects constrained to share one direction.}
\label{tab:glm-tau-sensitivity-alpha005-poisson}
\scriptsize
\setlength{\tabcolsep}{1pt}
\begin{tabular*}{\linewidth}{@{\extracolsep{\fill}}lccccccccc@{}}
\hline
$\delta$ & $s$ & $\tau$ & \texttt{MARV-SKAT} & \texttt{MARV-F-Burden} &\texttt{MARV-E-Burden} & Multi-SKAT & Burden & SKAT & SKAT-O \\
\hline
0 & 100 & 0.005 & 0.695 & 0.325 & 0.470 & -- & 0.335 & 0.630 & 0.605 \\
0 & 100 & 0.010 & 0.805 & 0.495 & 0.645 & -- & 0.505 & 0.645 & 0.740 \\
0 & 100 & 0.020 & 0.815 & 0.605 & 0.730 & -- & 0.525 & 0.445 & 0.685 \\
0 & 200 & 0.005 & 0.720 & 0.400 & 0.590 & -- & 0.375 & 0.675 & 0.650 \\
0 & 200 & 0.010 & 0.780 & 0.490 & 0.640 & -- & 0.460 & 0.575 & 0.695 \\
0 & 200 & 0.020 & 0.850 & 0.625 & 0.774 & -- & 0.535 & 0.510 & 0.720 \\
\hline
0.50 & 100 & 0.005 & 0.760 & 0.365 & 0.565 & -- & 0.355 & 0.665 & 0.655 \\
0.50 & 100 & 0.010 & 0.860 & 0.550 & 0.690 & -- & 0.525 & 0.700 & 0.785 \\
0.50 & 100 & 0.020 & 0.880 & 0.630 & 0.783 & -- & 0.560 & 0.530 & 0.740 \\
0.50 & 200 & 0.005 & 0.690 & 0.335 & 0.530 & -- & 0.320 & 0.620 & 0.650 \\
0.50 & 200 & 0.010 & 0.860 & 0.505 & 0.650 & -- & 0.520 & 0.690 & 0.765 \\
0.50 & 200 & 0.020 & 0.855 & 0.620 & 0.754 & -- & 0.570 & 0.560 & 0.790 \\
\hline
1.00 & 100 & 0.005 & 0.710 & 0.415 & 0.540 & -- & 0.425 & 0.500 & 0.595 \\
1.00 & 100 & 0.010 & 0.755 & 0.535 & 0.610 & -- & 0.505 & 0.515 & 0.625 \\
1.00 & 100 & 0.020 & 0.755 & 0.490 & 0.591 & -- & 0.415 & 0.385 & 0.540 \\
1.00 & 200 & 0.005 & 0.625 & 0.385 & 0.520 & -- & 0.405 & 0.535 & 0.555 \\
1.00 & 200 & 0.010 & 0.765 & 0.460 & 0.550 & -- & 0.440 & 0.520 & 0.605 \\
1.00 & 200 & 0.020 & 0.825 & 0.560 & 0.657 & -- & 0.490 & 0.435 & 0.635 \\
\hline
\end{tabular*}
\end{table}
\begin{table}[!htbp]
\centering
\caption{Empirical power at $\alpha=0.05$ for Binomial outcomes in the effect-strength sensitivity analysis with $\theta=0.05$. $\delta$ is the fraction of causal effects constrained to share one direction.}
\label{tab:glm-tau-sensitivity-alpha005-binomial}
\scriptsize
\setlength{\tabcolsep}{1pt}
\begin{tabular*}{\linewidth}{@{\extracolsep{\fill}}lccccccccc@{}}
\hline
$\delta$ & $s$ & $\tau$ & \texttt{MARV-SKAT} & \texttt{MARV-F-Burden} &\texttt{MARV-E-Burden} & Multi-SKAT & Burden & SKAT & SKAT-O \\
\hline
0 & 100 & 0.005 & 0.230 & 0.060 & 0.090 & -- & 0.050 & 0.050 & 0.050 \\
0 & 100 & 0.010 & 0.290 & 0.055 & 0.085 & -- & 0.055 & 0.110 & 0.065 \\
0 & 100 & 0.020 & 0.405 & 0.050 & 0.105 & -- & 0.070 & 0.150 & 0.080 \\
0 & 200 & 0.005 & 0.140 & 0.050 & 0.085 & -- & 0.045 & 0.065 & 0.060 \\
0 & 200 & 0.010 & 0.240 & 0.055 & 0.100 & -- & 0.055 & 0.100 & 0.085 \\
0 & 200 & 0.020 & 0.365 & 0.055 & 0.120 & -- & 0.050 & 0.210 & 0.090 \\
\hline
0.50 & 100 & 0.005 & 0.195 & 0.075 & 0.110 & -- & 0.055 & 0.060 & 0.065 \\
0.50 & 100 & 0.010 & 0.290 & 0.070 & 0.115 & -- & 0.075 & 0.100 & 0.075 \\
0.50 & 100 & 0.020 & 0.385 & 0.070 & 0.100 & -- & 0.080 & 0.140 & 0.090 \\
0.50 & 200 & 0.005 & 0.175 & 0.070 & 0.105 & -- & 0.090 & 0.080 & 0.090 \\
0.50 & 200 & 0.010 & 0.290 & 0.075 & 0.120 & -- & 0.090 & 0.105 & 0.105 \\
0.50 & 200 & 0.020 & 0.390 & 0.085 & 0.135 & -- & 0.090 & 0.155 & 0.110 \\
\hline
1.00 & 100 & 0.005 & 0.210 & 0.060 & 0.110 & -- & 0.095 & 0.075 & 0.105 \\
1.00 & 100 & 0.010 & 0.320 & 0.090 & 0.125 & -- & 0.115 & 0.110 & 0.125 \\
1.00 & 100 & 0.020 & 0.410 & 0.100 & 0.155 & -- & 0.120 & 0.160 & 0.145 \\
1.00 & 200 & 0.005 & 0.260 & 0.060 & 0.095 & -- & 0.065 & 0.075 & 0.095 \\
1.00 & 200 & 0.010 & 0.310 & 0.075 & 0.130 & -- & 0.085 & 0.115 & 0.105 \\
1.00 & 200 & 0.020 & 0.410 & 0.090 & 0.155 & -- & 0.085 & 0.170 & 0.120 \\
\hline
\end{tabular*}
\end{table}
\begin{table}[!htbp]
\centering
\caption{Empirical power at $\alpha=0.05$ for Gaussian outcomes in the effect-strength sensitivity analysis with $\theta=0.15$. $\delta$ is the fraction of causal effects constrained to share one direction.}
\label{tab:glm-tau-causal015-alpha005-gaussian}
\scriptsize
\setlength{\tabcolsep}{1pt}
\begin{tabular*}{\linewidth}{@{\extracolsep{\fill}}lccccccccc@{}}
\hline
$\delta$ & $s$ & $\tau$ & \texttt{MARV-SKAT} & \texttt{MARV-F-Burden} &\texttt{MARV-E-Burden} & Multi-SKAT & Burden & SKAT & SKAT-O \\
\hline
0 & 100 & 0.010 & 1.000 & 0.645 & 1.000 & 1.000 & 0.260 & 1.000 & 0.995 \\
0 & 100 & 0.020 & 1.000 & 0.710 & 1.000 & 1.000 & 0.360 & 1.000 & 1.000 \\
0 & 100 & 0.030 & 1.000 & 0.715 & 1.000 & 1.000 & 0.440 & 1.000 & 1.000 \\
0 & 200 & 0.010 & 1.000 & 0.690 & 1.000 & 1.000 & 0.265 & 1.000 & 1.000 \\
0 & 200 & 0.020 & 1.000 & 0.750 & 1.000 & 1.000 & 0.340 & 1.000 & 1.000 \\
0 & 200 & 0.030 & 1.000 & 0.735 & 1.000 & 1.000 & 0.410 & 1.000 & 1.000 \\
\hline
0.50 & 100 & 0.010 & 1.000 & 0.785 & 1.000 & 1.000 & 0.420 & 0.995 & 1.000 \\
0.50 & 100 & 0.020 & 1.000 & 0.845 & 1.000 & 1.000 & 0.525 & 1.000 & 1.000 \\
0.50 & 100 & 0.030 & 1.000 & 0.860 & 1.000 & 1.000 & 0.580 & 1.000 & 1.000 \\
0.50 & 200 & 0.010 & 1.000 & 0.735 & 1.000 & 1.000 & 0.455 & 1.000 & 0.995 \\
0.50 & 200 & 0.020 & 1.000 & 0.765 & 1.000 & 1.000 & 0.525 & 1.000 & 1.000 \\
0.50 & 200 & 0.030 & 1.000 & 0.785 & 1.000 & 1.000 & 0.565 & 1.000 & 1.000 \\
\hline
0.75 & 100 & 0.010 & 1.000 & 0.875 & 1.000 & 1.000 & 0.615 & 1.000 & 1.000 \\
0.75 & 100 & 0.020 & 1.000 & 0.890 & 1.000 & 1.000 & 0.740 & 1.000 & 1.000 \\
0.75 & 100 & 0.030 & 1.000 & 0.920 & 1.000 & 1.000 & 0.790 & 1.000 & 1.000 \\
0.75 & 200 & 0.010 & 1.000 & 0.875 & 1.000 & 0.995 & 0.655 & 1.000 & 1.000 \\
0.75 & 200 & 0.020 & 1.000 & 0.910 & 1.000 & 1.000 & 0.740 & 1.000 & 1.000 \\
0.75 & 200 & 0.030 & 1.000 & 0.930 & 1.000 & 1.000 & 0.780 & 1.000 & 1.000 \\
\hline
1.00 & 100 & 0.010 & 1.000 & 1.000 & 1.000 & 1.000 & 0.920 & 1.000 & 0.995 \\
1.00 & 100 & 0.020 & 1.000 & 1.000 & 1.000 & 1.000 & 0.975 & 1.000 & 1.000 \\
1.00 & 100 & 0.030 & 1.000 & 1.000 & 1.000 & 1.000 & 0.985 & 1.000 & 1.000 \\
1.00 & 200 & 0.010 & 1.000 & 1.000 & 1.000 & 0.990 & 0.905 & 1.000 & 1.000 \\
1.00 & 200 & 0.020 & 1.000 & 1.000 & 1.000 & 1.000 & 0.970 & 1.000 & 1.000 \\
1.00 & 200 & 0.030 & 1.000 & 0.995 & 1.000 & 1.000 & 0.985 & 1.000 & 1.000 \\
\hline
\end{tabular*}
\end{table}
\begin{table}[!htbp]
\centering
\caption{Empirical power at $\alpha=0.05$ for Poisson outcomes in the effect-strength sensitivity analysis with $\theta=0.15$. $\delta$ is the fraction of causal effects constrained to share one direction.}
\label{tab:glm-tau-causal015-alpha005-poisson}
\scriptsize
\setlength{\tabcolsep}{1pt}
\begin{tabular*}{\linewidth}{@{\extracolsep{\fill}}lccccccccc@{}}
\hline
$\delta$ & $s$ & $\tau$ & \texttt{MARV-SKAT} & \texttt{MARV-F-Burden} &\texttt{MARV-E-Burden} & Multi-SKAT & Burden & SKAT & SKAT-O \\
\hline
0 & 100 & 0.010 & 1.000 & 0.880 & 0.975 & -- & 0.775 & 0.485 & 0.895 \\
0 & 100 & 0.020 & 1.000 & 0.940 & 0.995 & -- & 0.660 & 0.250 & 0.730 \\
0 & 100 & 0.030 & 1.000 & 0.975 & 1.000 & -- & 0.490 & 0.165 & 0.525 \\
0 & 200 & 0.010 & 1.000 & 0.890 & 0.980 & -- & 0.790 & 0.550 & 0.915 \\
0 & 200 & 0.020 & 1.000 & 0.915 & 0.980 & -- & 0.655 & 0.305 & 0.745 \\
0 & 200 & 0.030 & 1.000 & 0.955 & 1.000 & -- & 0.565 & 0.205 & 0.615 \\
\hline
0.50 & 100 & 0.010 & 1.000 & 0.830 & 0.970 & -- & 0.710 & 0.500 & 0.865 \\
0.50 & 100 & 0.020 & 1.000 & 0.890 & 0.995 & -- & 0.585 & 0.345 & 0.695 \\
0.50 & 100 & 0.030 & 1.000 & 0.920 & 0.989 & -- & 0.455 & 0.255 & 0.540 \\
0.50 & 200 & 0.010 & 1.000 & 0.815 & 0.955 & -- & 0.745 & 0.540 & 0.930 \\
0.50 & 200 & 0.020 & 1.000 & 0.875 & 0.974 & -- & 0.560 & 0.320 & 0.715 \\
0.50 & 200 & 0.030 & 1.000 & 0.945 & 0.988 & -- & 0.510 & 0.220 & 0.560 \\
\hline
0.75 & 100 & 0.010 & 1.000 & 0.795 & 0.935 & -- & 0.700 & 0.545 & 0.910 \\
0.75 & 100 & 0.020 & 1.000 & 0.840 & 0.967 & -- & 0.505 & 0.400 & 0.650 \\
0.75 & 100 & 0.030 & 1.000 & 0.915 & 0.983 & -- & 0.540 & 0.280 & 0.630 \\
0.75 & 200 & 0.010 & 1.000 & 0.790 & 0.930 & -- & 0.685 & 0.530 & 0.885 \\
0.75 & 200 & 0.020 & 0.990 & 0.875 & 0.957 & -- & 0.625 & 0.405 & 0.740 \\
0.75 & 200 & 0.030 & 1.000 & 0.920 & 0.983 & -- & 0.450 & 0.355 & 0.555 \\
\hline
1.00 & 100 & 0.010 & 0.985 & 0.905 & 0.969 & -- & 0.765 & 0.540 & 0.845 \\
1.00 & 100 & 0.020 & 0.990 & 0.930 & 0.972 & -- & 0.605 & 0.540 & 0.670 \\
1.00 & 100 & 0.030 & 0.995 & 0.925 & 0.982 & -- & 0.545 & 0.545 & 0.620 \\
1.00 & 200 & 0.010 & 0.975 & 0.845 & 0.955 & -- & 0.690 & 0.590 & 0.835 \\
1.00 & 200 & 0.020 & 0.985 & 0.910 & 0.984 & -- & 0.630 & 0.555 & 0.730 \\
1.00 & 200 & 0.030 & 0.995 & 0.935 & 0.982 & -- & 0.495 & 0.495 & 0.565 \\
\hline
\end{tabular*}
\end{table}
\begin{table}[!htbp]
\centering
\caption{Empirical power at $\alpha=0.05$ for Binomial outcomes in the effect-strength sensitivity analysis with $\theta=0.15$. $\delta$ is the fraction of causal effects constrained to share one direction.}
\label{tab:glm-tau-causal015-alpha005-binomial}
\scriptsize
\setlength{\tabcolsep}{1pt}
\begin{tabular*}{\linewidth}{@{\extracolsep{\fill}}lccccccccc@{}}
\hline
$\delta$ & $s$ & $\tau$ & \texttt{MARV-SKAT} & \texttt{MARV-F-Burden} &\texttt{MARV-E-Burden} & Multi-SKAT & Burden & SKAT & SKAT-O \\
\hline
0 & 100 & 0.010 & 0.840 & 0.085 & 0.220 & -- & 0.085 & 0.625 & 0.405 \\
0 & 100 & 0.020 & 0.920 & 0.100 & 0.270 & -- & 0.100 & 0.810 & 0.640 \\
0 & 100 & 0.030 & 0.965 & 0.085 & 0.290 & -- & 0.100 & 0.890 & 0.710 \\
0 & 200 & 0.010 & 0.855 & 0.105 & 0.220 & -- & 0.105 & 0.645 & 0.430 \\
0 & 200 & 0.020 & 0.940 & 0.130 & 0.275 & -- & 0.110 & 0.845 & 0.610 \\
0 & 200 & 0.030 & 0.965 & 0.105 & 0.280 & -- & 0.090 & 0.900 & 0.700 \\
\hline
0.50 & 100 & 0.010 & 0.845 & 0.190 & 0.335 & -- & 0.155 & 0.630 & 0.375 \\
0.50 & 100 & 0.020 & 0.955 & 0.235 & 0.410 & -- & 0.230 & 0.835 & 0.595 \\
0.50 & 100 & 0.030 & 0.975 & 0.225 & 0.450 & -- & 0.195 & 0.920 & 0.745 \\
0.50 & 200 & 0.010 & 0.860 & 0.160 & 0.295 & -- & 0.150 & 0.575 & 0.365 \\
0.50 & 200 & 0.020 & 0.955 & 0.220 & 0.330 & -- & 0.190 & 0.780 & 0.610 \\
0.50 & 200 & 0.030 & 0.955 & 0.200 & 0.430 & -- & 0.225 & 0.880 & 0.695 \\
\hline
0.75 & 100 & 0.010 & 0.825 & 0.285 & 0.475 & -- & 0.235 & 0.615 & 0.525 \\
0.75 & 100 & 0.020 & 0.935 & 0.370 & 0.590 & -- & 0.325 & 0.805 & 0.695 \\
0.75 & 100 & 0.030 & 0.980 & 0.355 & 0.605 & -- & 0.330 & 0.910 & 0.780 \\
0.75 & 200 & 0.010 & 0.795 & 0.285 & 0.430 & -- & 0.260 & 0.585 & 0.490 \\
0.75 & 200 & 0.020 & 0.910 & 0.365 & 0.545 & -- & 0.330 & 0.770 & 0.660 \\
0.75 & 200 & 0.030 & 0.960 & 0.380 & 0.585 & -- & 0.410 & 0.895 & 0.750 \\
\hline
1.00 & 100 & 0.010 & 0.870 & 0.525 & 0.700 & -- & 0.505 & 0.575 & 0.645 \\
1.00 & 100 & 0.020 & 0.915 & 0.645 & 0.820 & -- & 0.605 & 0.760 & 0.805 \\
1.00 & 100 & 0.030 & 0.960 & 0.700 & 0.855 & -- & 0.670 & 0.870 & 0.875 \\
1.00 & 200 & 0.010 & 0.770 & 0.425 & 0.555 & -- & 0.380 & 0.535 & 0.545 \\
1.00 & 200 & 0.020 & 0.890 & 0.535 & 0.780 & -- & 0.515 & 0.740 & 0.710 \\
1.00 & 200 & 0.030 & 0.925 & 0.600 & 0.850 & -- & 0.585 & 0.790 & 0.810 \\
\hline
\end{tabular*}
\end{table}
\end{document}